\documentclass[journal=jpcafh,manuscript=article]{achemso}
\usepackage[T1]{fontenc}
\usepackage{amsmath}
\usepackage{bm}
\usepackage{booktabs}
\usepackage{array}
\usepackage{graphicx}
\usepackage{xcolor}
\usepackage{upquote}
\SectionNumbersOn
\graphicspath{{./}}

\makeatletter
\renewcommand\section{\@startsection{section}{1}{\z@}{-3.5ex \@plus -1ex \@minus -.2ex}{2.3ex \@plus .2ex}{\normalfont\Large\bfseries\raggedright}}
\renewcommand\subsection{\@startsection{subsection}{2}{\z@}{-3.25ex \@plus -1ex \@minus -.2ex}{1.5ex \@plus .2ex}{\normalfont\large\bfseries\raggedright}}
\let\acs@section\section
\makeatother

\newcommand{\Eh}{E_\mathrm{h}}
\newcommand{\xc}{\mathrm{xc}}
\newcommand{\dd}{\mathrm{d}}
\newcommand{\pd}[2]{\frac{\partial #1}{\partial #2}}
\newcommand{\vr}{\mathbf{r}}
\newcommand{\mat}[1]{\mathbf{#1}}
\newcommand{\code}[1]{\texttt{#1}}
\newcommand{\erho}{e_{\rho}}
\newcommand{\esig}{e_{\sigma}}
\renewcommand{\topfraction}{0.8}\renewcommand{\floatpagefraction}{0.75}\renewcommand{\textfraction}{0.15}

\title{Kohn--Sham Density Functional Theory on a Grid Is Ordinary Calculus: From Quadrature Weights to Nuclear Forces}
\author{Shadan Ghassemi Tabrizi}
\email{s.ghassemi-tabrizi@hzdr.de}
\affiliation{Computational System Sciences, Technische Universit\"at Dresden, 01187 Dresden, Germany}
\alsoaffiliation{Center for Advanced Systems Understanding (CASUS), Am Untermarkt 20, 02826
G\"orlitz, Germany}

\makeatletter\let\SImaketitle\@maketitle\let\SItitle\@title\makeatother

\begin{document}

\begin{abstract}
Kohn--Sham density functional theory is taught in the language of functional calculus, but a program sums the exchange--correlation energy over grid points and builds matrices and nuclear gradients from derivatives
of the energy density. This tutorial starts from the program. Once basis set and quadrature rule are fixed, the
computed energy is an ordinary function of finitely many numbers. The partial derivative of the local exchange energy with respect to the density at a grid point, divided by the quadrature weight, is the exchange potential. Derivatives of the computed energy give the Kohn--Sham matrix without second derivatives of the density, the Kohn--Sham equations as
stationarity conditions, and nuclear gradients that include the moving grid points and changing weights. On a coarse grid, omitting these terms can bring a gradient closer to the converged value, although it is no
longer the derivative of the computed energy: differences of energies on one grid test the implementation, refining
the grid tests the grid. A small neural network shows how stationarity simplifies parameter derivatives and how a close fit can hide a cusp.
\end{abstract}

\section{Introduction}

Most chemists meet Kohn--Sham density functional theory (DFT) twice. In the
lecture\cite{parryang1989,kochholthausen2001} it is written in the language of functional calculus: the energy is a
functional $E[\rho]$ of the density,\cite{hk1964} the exchange--correlation potential is a functional derivative,
$v_\xc(\vr) = \delta E_\xc/\delta\rho(\vr)$, and the Kohn--Sham equations\cite{ks1965} are the Euler--Lagrange
equations of a constrained minimization.

In a molecular program with atom-centered basis functions none of this is visible. The program holds no function $v_\xc(\vr)$. It adds up the
exchange--correlation energy over a few thousand points per atom, asks a library such as Libxc\cite{libxc2018} for
three numbers at every point, and builds the Kohn--Sham matrix from them with the chain rule. The potential of a gradient-dependent functional contains
second derivatives of the density, but the program builds the Kohn--Sham matrix without evaluating them. Its forces contain ``weight derivatives'',
which some programs include and others leave out by default. A newcomer can easily conclude that the program
approximates the theory of the lecture by a route that is too technical to follow.

This tutorial takes the opposite route and starts from the program. It rests on one statement:
\begin{quote}
Once the basis set and the quadrature rule are fixed, the Kohn--Sham energy is an ordinary function of finitely many
numbers. The Kohn--Sham matrix, the nuclear gradients, and the derivatives with respect to the parameters of a
functional are ordinary derivatives of this one function.
\end{quote}
The quadrature rule says how the points and weights follow from the positions of the nuclei; the points move with the
nuclei, which will matter in Section~\ref{sec:forces}. Table~\ref{tab:dictionary} translates the terms of the lecture
into this picture, and the sections follow its rows; Section~\ref{sec:calculation} brings the pieces together in one
self-consistent cycle.
Each derivative is checked in the same way: it is compared with a difference quotient of energies. We assume the
Hartree--Fock--Roothaan method at the level of ref~\citenum{szabo1996} and use atomic units (energies in hartree,
$\Eh$; lengths in bohr).

\begin{table*}
  \caption{The Terms of the Lecture and What a Program Does}
  \label{tab:dictionary}
  \begin{tabular}{@{}>{\raggedright\arraybackslash}p{0.29\textwidth}>{\raggedright\arraybackslash}p{0.57\textwidth}c@{}}
    \toprule
    in the lecture & in the program & section \\
    \midrule
    energy functional $E[\rho]$ &
      a function $E(\mat{P};\mat{R})$ of the density matrix: integrals times elements of $\mat{P}$, plus the sum
      $\sum_g w_g\,e(\rho_g,\sigma_g)$ over grid points & \ref{sec:function} \\ \addlinespace
    functional derivative $\delta E/\delta\rho(\vr)$ &
      for a local functional such as LDA exchange, the partial derivative with respect to the density at a point, divided by the weight of the point, $(1/w_g)\,\partial E_x/\partial\rho_g$; in a basis set only its matrix elements are needed &
      \ref{sec:derivative} \\ \addlinespace
    potential $v_\xc(\vr)$, with second derivatives of the density for gradient-dependent functionals &
      not formed for a gradient-dependent functional; the matrix $\partial E_\xc/\partial P_{\mu\nu}$ follows from the chain rule and needs only
      $\partial e/\partial\rho$ and $\partial e/\partial\sigma$ & \ref{sec:matrices}, \ref{sec:gradients} \\ \addlinespace
    Kohn--Sham equations as Euler--Lagrange equations &
      $\mat{F}\mat{C} = \mat{S}\mat{C}\bm{\varepsilon}$ with $\mat{F} = \partial E/\partial\mat{P}$: the stationary
      point of the function for orthonormal orbitals & \ref{sec:matrices}, \ref{sec:calculation} \\ \addlinespace
    forces on the nuclei &
      minus the total derivative of the function with respect to the positions of the nuclei, including the points
      and the weights of the grid & \ref{sec:forces} \\ \addlinespace
    a new functional, possibly a neural network &
      for a closed-shell GGA, a new rule for three numbers per point: $e$, $\partial e/\partial\rho$, $\partial e/\partial\sigma$ &
      \ref{sec:networks} \\
    \bottomrule
  \end{tabular}
\end{table*}

None of this is new as a method. Kohn--Sham theory was formulated in this way for finite basis sets and numerical
quadrature in the early 1990s,\cite{pgj1992,jgp1993} the corresponding point was made for plane
waves,\cite{whitebird1994} and the formulas are collected in reviews.\cite{lehtola2020} Recent work generates higher
derivatives automatically and stresses that on a finite grid the directly differentiated form is the one that is
consistent with the computed energy,\cite{lehtola2026} and differentiable quantum-chemistry programs, including those used to train machine-learned functionals, rest on the same view.\cite{tamayo2018,li2021,kasim2021,pyscfad2022} Teaching material shows how a calculation is carried out: by hand
or in a spreadsheet,\cite{baseden2014,rangkuti2024,ivanov2024} in notebooks,\cite{hirschi2023,echem2023} or in
reference implementations.\cite{psi4numpy2018} What is missing, in our experience, is a presentation for the newcomer
that starts from the function instead of arriving at it, and that obtains the Kohn--Sham matrix, the nuclear
gradient with the response of the grid, and the derivative with respect to a parameter of the functional from this one function, each tested against energies.

The examples are deliberately small: closed-shell systems of hydrogen and helium with s-type Gaussian basis functions
and all nuclei on one axis, treated with Hartree--Fock, the local density approximation (LDA), the functional of
Perdew, Burke, and Ernzerhof (PBE),\cite{pbe1996} and the hybrid PBE0.\cite{pbe0adamo1999} These restrictions shorten
the integrals; every statement about derivatives holds for general basis sets. The numbers and figures for hydrogen and helium come from a
Python program of about 300 lines (with NumPy\cite{numpy2020} and SciPy\cite{scipy2020}) and the scripts that call it.
They are provided with the Supporting Information and in a public repository,\cite{coderepo} and the total energies of the program agree
with those of PySCF\cite{pyscf2020} to $10^{-13}\,\Eh$ on the same grid; one example, water, was calculated with PySCF itself. Interactive
versions of several figures are on the web.\cite{webpages}
\section{The Discretized Energy}
\label{sec:function}

In a basis of real functions $\chi_\mu(\vr)$ a closed-shell determinant is described by the density matrix
$P_{\mu\nu} = 2\sum_i^\mathrm{occ} C_{\mu i}C_{\nu i}$. The density is
$\rho(\vr) = \sum_{\mu\nu}P_{\mu\nu}\,\chi_\mu(\vr)\chi_\nu(\vr)$, and the energy for a functional with the fraction
$a_x$ of exact exchange is
\begin{equation}
\begin{split}
  E ={}& \sum_{\mu\nu} P_{\mu\nu}h_{\mu\nu}
    + \frac12\sum_{\mu\nu\lambda\kappa} P_{\mu\nu}P_{\lambda\kappa}\,(\mu\nu|\lambda\kappa) \\
   & - \frac{a_x}{4}\sum_{\mu\nu\lambda\kappa} P_{\mu\nu}P_{\lambda\kappa}\,(\mu\lambda|\nu\kappa)
    + E_\xc + V_\mathrm{nn} .
\end{split}
  \label{eq:energy}
\end{equation}
The one-electron integrals $h_{\mu\nu}$, the two-electron integrals, and the repulsion $V_\mathrm{nn}$ of the nuclei
are those of Hartree--Fock theory,\cite{szabo1996} and these terms are polynomials in the elements of $\mat{P}$. For a
hybrid functional, $E_\xc$ is the remaining semilocal part: for PBE0, $a_x = 1/4$, and $E_\xc$ contains three quarters
of PBE exchange and all of PBE correlation, so that no exchange is counted twice.

The exchange--correlation energy of a generalized gradient approximation (GGA) is
$E_\xc = \int e(\rho,\sigma)\,\dd\vr$ with $\sigma = |\nabla\rho|^2$. The functional is defined by $e(\rho,\sigma)$,
an ordinary function of two numbers: the energy per unit volume. (Libraries return the energy per electron, $e/\rho$.)
In the LDA, $e$ depends on $\rho$ alone, and its exchange part,\cite{dirac1930} $e_x = -C_x\,\rho^{4/3}$ with
$C_x = \tfrac34(3/\pi)^{1/3}$, is our first example. The integral cannot be done in closed form and is replaced by a
sum over grid points,\cite{becke1988grid}
\begin{equation}
  E_\xc = \sum_g w_g\, e(\rho_g,\sigma_g) .
  \label{eq:excsum}
\end{equation}
Here $\rho_g$ and $\sigma_g$ are the density and its squared gradient at the point $\vr_g$, and the weight $w_g$ is
the volume that the point stands for. In a molecule every atom carries its own grid, and smooth cell functions divide
space among the atoms.\cite{becke1988grid} Points and weights are fixed once the positions of the nuclei are fixed
(Supporting Information).

The equals sign in eq~\ref{eq:excsum} is meant literally. From here on the sum is not an approximation to be improved
later, but the definition of the energy that the program computes. The energy is then a function
\begin{equation}
  E = E(\mat{P};\mat{R})
  \label{eq:function}
\end{equation}
of the elements of the density matrix, for given positions $\mat{R}$ of the nuclei. It is built from sums, products,
and the elementary function $e$.

\begin{figure}
  \includegraphics{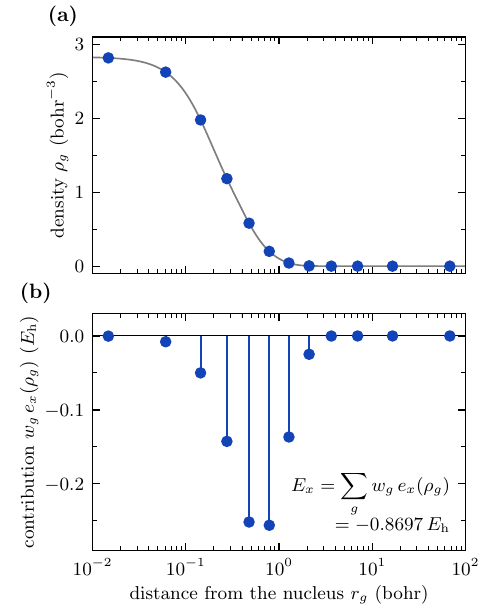}
  \caption{The exchange energy of helium (LDA, 6-31G) on a grid of 12 radii. (a) The density at the points; the gray
  line is the density between them. (b) The contribution $w_g\,e_x(\rho_g)$ of each point. The weight of a point grows
  with the volume it stands for, so that the largest contributions come from radii between 0.3 and 1.3~bohr.}
  \label{fig:twelve}
\end{figure}

Figure~\ref{fig:twelve} shows how little is behind the sum. Helium in the 6-31G basis\cite{g631g1972} has two s
functions: a narrow one ($\chi_1$), a fixed combination of three Gaussians, and a wide one ($\chi_2$), a single Gaussian. For an atom the angles can be integrated exactly, so that the
grid is a set of radii. The LDA calculation, converged on 60 radii, gives the density matrix $P_{11} \approx 0.6634$,
$P_{12} \approx 0.6107$, $P_{22} \approx 0.5621$ (Supporting Information). On 12 radii the exchange energy of this
density is a sum of twelve numbers, $-0.86966\,\Eh$; with 24 radii it is
$-0.86949\,\Eh$ and converged to five digits. Twelve radii are too few for a real calculation, but every relation
that is derived below for the sum holds on this grid exactly.

\section{The Functional Derivative on a Grid}
\label{sec:derivative}

\begin{figure*}
  \includegraphics[width=\textwidth]{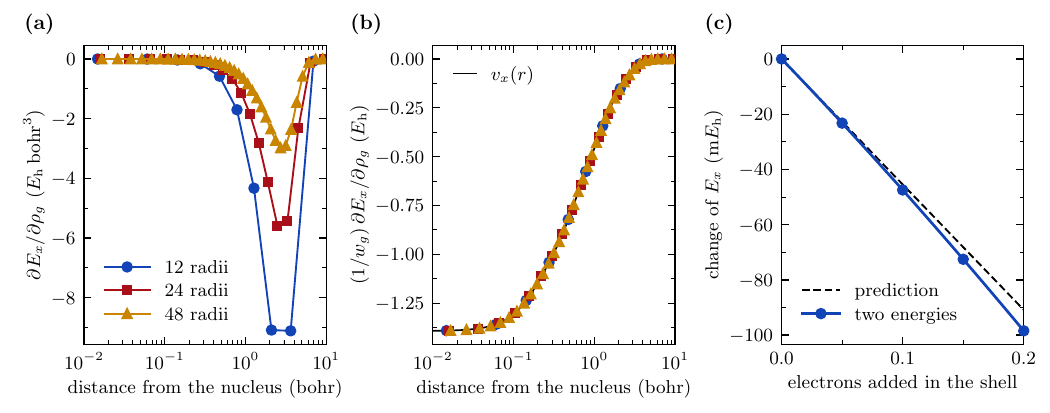}
  \caption{The functional derivative of the exchange energy of helium (LDA). In (a) and (b) the density is that of the
  converged LDA calculation in the 6-31G basis; in (c) it is changed on purpose. (a) The partial derivatives with respect to the densities at the grid
  points depend on the grid. (b) Divided by the weights, they lie on one curve, the functional derivative $v_x(r)$.
  (c) Test: electrons are added in a thin spherical shell of radius 1~bohr. The functional derivative predicts the
  tangent (black, dashed) to the change of the energy (blue, from differences of energies).}
  \label{fig:fd}
\end{figure*}

Regard the twelve densities of Figure~\ref{fig:twelve} for a moment as independent variables. The exchange energy
$E_x = \sum_g w_g\,e_x(\rho_g)$ then has twelve partial derivatives,
\begin{equation}
  \pd{E_x}{\rho_g} = w_g\,e_x'(\rho_g) = -\tfrac43\,C_x\,w_g\,\rho_g^{1/3} ,
  \label{eq:partial}
\end{equation}
each of which says by how much the energy changes per unit change of the density at one point alone. These derivatives
depend on the grid. At a given density the derivative is proportional to the weight: a point that stands for a larger volume has a derivative of larger magnitude, and on a finer grid, where each point stands for a smaller volume, the derivatives are smaller in magnitude (Figure~\ref{fig:fd}a). Dividing by the weights removes this dependence: the
quotients $(1/w_g)\,\partial E_x/\partial\rho_g = e_x'(\rho_g)$ lie on one curve, whatever the grid
(Figure~\ref{fig:fd}b). This curve is the functional derivative of LDA exchange.

The textbook defines the functional derivative as the function that gives the change of the energy to first order for
an arbitrary small change of the density,
\begin{equation}
  E[\rho+\delta\rho] - E[\rho] = \int \frac{\delta E}{\delta\rho(\vr)}\,\delta\rho(\vr)\,\dd\vr + \dots
  \label{eq:fddef}
\end{equation}
For a function of the densities at the grid points, the change to first order is the total differential. We write it
with the weights taken out:
\begin{equation}
  \dd E = \sum_g \pd{E}{\rho_g}\,\dd\rho_g
        = \sum_g w_g \biggl[\frac{1}{w_g}\pd{E}{\rho_g}\biggr] \dd\rho_g .
  \label{eq:differential}
\end{equation}
This is the quadrature of the integral in eq~\ref{eq:fddef} if we identify
\begin{equation}
  \frac{\delta E}{\delta\rho(\vr_g)} \;\longleftrightarrow\; \frac{1}{w_g}\pd{E}{\rho_g} .
  \label{eq:correspondence}
\end{equation}
The right-hand side is the discrete counterpart of the left. For a local functional such as LDA exchange it agrees
with the continuum potential point by point, whatever the grid. Since $w_g\,\dd\rho_g$ is the number of electrons that are added at point $g$, the functional derivative is the change
of the energy per added electron. For the exchange energy of the LDA it is the familiar potential
$v_x = e_x'(\rho) = -(3\rho/\pi)^{1/3}$.

Figure~\ref{fig:fd}c tests this with numbers. Electrons are added to the density of helium in a thin spherical shell
of radius 1~bohr, and the exchange energy is calculated again. Equation~\ref{eq:fddef} predicts a change of
$-0.4543\,\Eh$ per added electron, the mean of $v_x$ over the shell. For 0.001 electrons the energy changes by
$-0.455$~m$\Eh$ and for 0.01 electrons by $-4.564$~m$\Eh$ (predicted: $-0.454$ and $-4.543$~m$\Eh$). The prediction is
the tangent to the curve, as it must be for a first derivative. The test follows $E_x$ along a prescribed change
of the density; it is not an electron affinity, since the other electrons are not allowed to adjust. The shell and
the grid are described in the Supporting Information.

For the exchange energy of the LDA, dividing by the weight thus recovers the continuum potential point by point. In
a molecular calculation, however, the densities at the grid points are not independent. All of them follow from the elements of the density matrix, three for helium in this basis, and a change of one element changes the density at many points at once. The
changes that are possible in a basis set therefore do not determine the potential at every point, only its matrix
elements. This is why a program needs the products $w_g\,e'(\rho_g) = \partial E_\xc/\partial\rho_g$ and never the
potential by itself. The next section follows them through the energy sum.
\section{The Kohn--Sham Matrix}
\label{sec:matrices}

The density at a grid point is linear in the elements of the density matrix, with the derivative
$\partial\rho_g/\partial P_{\mu\nu} = \chi_\mu(\vr_g)\chi_\nu(\vr_g)$. For a functional of the density alone the
chain rule gives
\begin{equation}
\begin{split}
  V^\xc_{\mu\nu} \equiv \pd{E_\xc}{P_{\mu\nu}}
  &= \sum_g \pd{E_\xc}{\rho_g}\,\pd{\rho_g}{P_{\mu\nu}} \\
  &= \sum_g w_g\,e'(\rho_g)\,\chi_\mu(\vr_g)\,\chi_\nu(\vr_g) .
\end{split}
  \label{eq:vxclda}
\end{equation}
This is the exchange--correlation matrix of an LDA calculation. Read as a quadrature, the sum is the matrix element
$\int\chi_\mu\,v_\xc\,\chi_\nu\,\dd\vr$ of the potential, so that on a fine grid the two pictures agree. But
eq~\ref{eq:vxclda} was obtained without any mention of a potential, and it is exact for the energy that the program
computes, on any grid, however coarse.

The other terms of eq~\ref{eq:energy} are polynomials in the elements of $\mat{P}$ and are differentiated at sight:
\begin{equation}
  F_{\mu\nu} \equiv \pd{E}{P_{\mu\nu}} = h_{\mu\nu} + J_{\mu\nu} - \frac{a_x}{2}K_{\mu\nu} + V^\xc_{\mu\nu} ,
  \label{eq:fock}
\end{equation}
where $J_{\mu\nu} = \sum_{\lambda\kappa}P_{\lambda\kappa}(\mu\nu|\lambda\kappa)$ is the Coulomb matrix and
$K_{\mu\nu} = \sum_{\lambda\kappa}P_{\lambda\kappa}(\mu\lambda|\nu\kappa)$ the exchange matrix. This is the Kohn--Sham matrix. Exact
exchange enters without ceremony. In the language of potentials a hybrid functional requires the generalized
Kohn--Sham scheme,\cite{seidl1996} because the exchange operator is not a multiplicative potential. Here exact
exchange is one more term of the energy function, and $-\tfrac12 a_x\mat{K}$ is its derivative.

The test with two energies needs none of these formulas. A diagonal element of $\mat{P}$ is changed by $+h$ and by
$-h$, with $h = 10^{-4}$, and the difference of the two energies is divided by $2h$. An off-diagonal element is
changed together with its transpose: $P_{12}$ and $P_{21}$ are both changed by $+h/2$ and both by $-h/2$. (Changing
each of them by the full step would give twice the matrix element, because the energy contains both.) For helium the
result agrees with eq~\ref{eq:fock} to $2\times10^{-10}\,\Eh$. This test takes a few lines to write, and we use it throughout. It catches errors in a derivative, not in the energy itself: a term that
is missing from both passes (Section~\ref{sec:calculation}).

Why does an eigenvalue problem appear? The test above changes $\mat{P}$ to matrices that no orbital produces (with
$P_{11}$, the number of electrons changes), and $\mat{F}$ does not vanish at the minimum of the energy: for helium
$F_{11} = -0.280\,\Eh$ there. In a calculation the elements of $\mat{P}$ cannot be varied freely, because $\mat{P}$ is built
from orthonormal occupied orbitals. For one doubly occupied orbital with the coefficient vector $\mat{c}$ we have
$\mat{P} = 2\,\mat{c}\mat{c}^T$ and the normalization $\mat{c}^T\mat{S}\mat{c} = 1$, where $\mat{S}$ is the overlap
matrix. A small change $\dd\mat{c}$ of the coefficients changes the energy by
\begin{equation}
  \dd E = \sum_{\mu\nu}F_{\mu\nu}\,\dd P_{\mu\nu} = 4\,\dd\mat{c}^T\mat{F}\mat{c} .
  \label{eq:dE}
\end{equation}
The normalization admits only changes with $\dd\mat{c}^T\mat{S}\mat{c} = 0$. The energy is stationary if $\dd E$
vanishes for all admitted changes, that is, if $\mat{F}\mat{c}$ is orthogonal to every vector to which
$\mat{S}\mat{c}$ is orthogonal. This is the case if and only if the two vectors are parallel,
\begin{equation}
  \mat{F}\mat{c} = \varepsilon\,\mat{S}\mat{c} .
  \label{eq:roothaan}
\end{equation}
For several occupied orbitals the same argument gives $\mat{F}\mat{C} = \mat{S}\mat{C}\bm{\varepsilon}$ (Supporting
Information). The Roothaan--Hall equations\cite{roothaan1951,hall1951} of Kohn--Sham theory are thus the condition
for a stationary point of an ordinary function under an ordinary constraint, and the orbital energy $\varepsilon$
enters as a Lagrange multiplier.

\begin{figure}
  \includegraphics{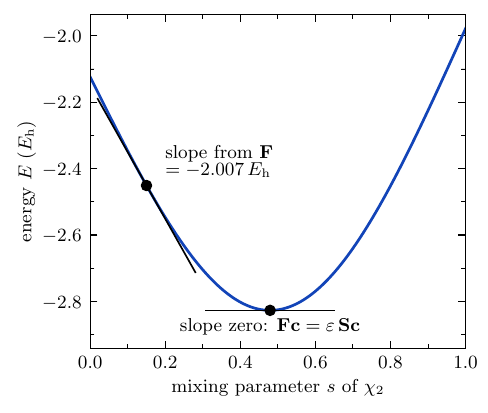}
  \caption{Energy of helium (LDA, 6-31G) as a function of the mixing parameter $s$: the two coefficients of
  the doubly occupied orbital are proportional to $(1-s,\,s)$ before normalization. The black lines are tangents whose slopes were calculated from the Kohn--Sham matrix with
  eq~\ref{eq:dE}. The slope is zero where $\mat{F}\mat{c}$ is a multiple of $\mat{S}\mat{c}$.}
  \label{fig:stationarity}
\end{figure}

Figure~\ref{fig:stationarity} shows this for helium. The two coefficients of the orbital are taken proportional to
$(1-s,\,s)$ and normalized. At $s = 0.15$ the slope from eq~\ref{eq:dE} is $-2.0072\,\Eh$, as is the slope from
two energies. There the two quotients $(\mat{F}\mat{c})_\mu/(\mat{S}\mat{c})_\mu$ are $0.043$ and $-0.590\,\Eh$:
$\mat{F}\mat{c}$ is not a multiple of $\mat{S}\mat{c}$. At the minimum, $s = 0.479$, both quotients are $-0.5564\,\Eh$, the orbital energy, and the slope is zero although no element of $\mat{F}$ is.
\section{Gradient-Dependent Functionals}
\label{sec:gradients}

For a functional that depends on the density and on $\sigma = |\nabla\rho|^2$, textbooks give the potential
\begin{equation}
  v_\xc = \pd{e}{\rho} - \nabla\cdot\Bigl(2\,\pd{e}{\sigma}\,\nabla\rho\Bigr) .
  \label{eq:vxcgga}
\end{equation}
The second term comes from an integration by parts and contains second derivatives of the density. Where does it come
from in the picture of the grid, and why is it absent from programs?

\begin{figure*}
  \includegraphics[width=\textwidth]{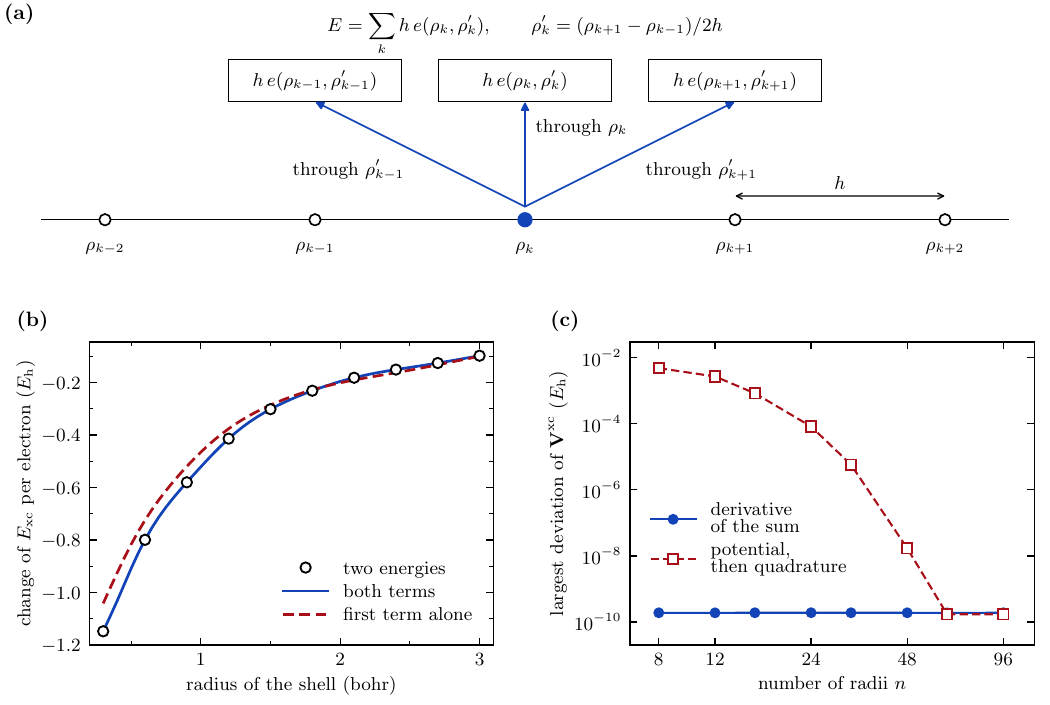}
  \caption{Gradient-dependent functionals. (a) A model in one dimension: on points with the spacing $h$, the density at point $k$ enters three terms of the energy, its own and, through the slopes, those of its two neighbors. (A molecular program takes the gradient from the basis functions instead, eq~\ref{eq:dsigma}.) (b) Change of the
  exchange--correlation energy of helium (PBE) per electron added in a thin shell. Circles: from two energies. Blue:
  both terms of eq~\ref{eq:vxcgga}. Red, dashed: the first term alone. (c) Largest deviation of the
  exchange--correlation matrix of helium (PBE; fixed density matrix of the converged calculation with 60 radii) from
  difference quotients of $E_\xc$ on the same grid of $n$ radii. Blue: the derivative of the sum,
  eq~\ref{eq:vxcmatrix}; its deviation is the accuracy of the difference quotient. Red, dashed: the potential of
  eq~\ref{eq:vxcgga}, evaluated at the points and integrated numerically.}
  \label{fig:gradients}
\end{figure*}

Consider a density on equally spaced points of one dimension and an energy $E = \sum_k h\,e(\rho_k,\rho'_k)$ that
depends on the density and on its slope. If the slope is formed from the neighbors,
$\rho'_k = (\rho_{k+1}-\rho_{k-1})/2h$, the density at point $k$ enters three terms of the sum
(Figure~\ref{fig:gradients}a). For a point in the interior, the partial derivative, divided by the weight $h$, is therefore
\begin{equation}
\begin{split}
  \frac1h\,\pd{E}{\rho_k} ={}& \Bigl(\pd{e}{\rho}\Bigr)_{\!k} \\
    & - \frac{1}{2h}\biggl[\Bigl(\pd{e}{\rho'}\Bigr)_{\!k+1} - \Bigl(\pd{e}{\rho'}\Bigr)_{\!k-1}\biggr] .
\end{split}
  \label{eq:threeterms}
\end{equation}
The second line is the difference quotient of $\partial e/\partial\rho'$, and with
$\partial e/\partial\rho' = 2\,(\partial e/\partial\sigma)\,\rho'$ this is the one-dimensional form of
eq~\ref{eq:vxcgga}. The divergence term is not an additional rule of functional calculus. It is what the chain rule
gives when the density at one point also enters the gradients at the neighboring points. Integration by parts is the
continuum version of regrouping the sum.

The test of Section~\ref{sec:derivative} shows the size of the second term (Figure~\ref{fig:gradients}b). For
electrons added to the PBE density of helium in a shell at 1~bohr, the exchange--correlation energy changes by
$-0.5213\,\Eh$ per electron. Equation~\ref{eq:vxcgga} gives the same value; its first term alone gives $-0.4651\,\Eh$.

In a basis set no differences between neighboring points are needed, because the gradient of the density is known
analytically. Like the density, it is linear in the density matrix:
\begin{equation}
\begin{split}
  \nabla\rho_g &= \sum_{\mu\nu}P_{\mu\nu}\,\nabla(\chi_\mu\chi_\nu)_g , \\
  \pd{\sigma_g}{P_{\mu\nu}} &= 2\,\nabla\rho_g\cdot\nabla(\chi_\mu\chi_\nu)_g .
\end{split}
  \label{eq:dsigma}
\end{equation}
The energy $E_\xc = \sum_g w_g\,e(\rho_g,\sigma_g)$ depends on $\mat{P}$ through $\rho_g$ and through $\sigma_g$, and
the chain rule gives
\begin{equation}
\begin{split}
  V^\xc_{\mu\nu} = \sum_g w_g\Bigl[&\erho\,\chi_\mu\chi_\nu \\
   & + 2\,\esig\,\nabla\rho\cdot\nabla(\chi_\mu\chi_\nu)\Bigr]_g ,
\end{split}
  \label{eq:vxcmatrix}
\end{equation}
with $\erho = \partial e/\partial\rho$ and $\esig = \partial e/\partial\sigma$. This is the working equation of
molecular programs.\cite{pgj1992,lehtola2020} It needs first derivatives of $e$ and of the basis functions, and no
second derivatives of anything. (The nuclear gradients of Section~\ref{sec:forces} do need second derivatives of the
basis functions, because $\sigma$ changes when a basis function or a grid point moves.) It also explains the interface of functional libraries: for every point they return
the energy per electron, $e/\rho$, and the two partial derivatives of $e$, which Libxc calls \code{zk}, \code{vrho},
and \code{vsigma}.\cite{libxc2018}

\begin{figure*}[t]
  \includegraphics[width=\textwidth]{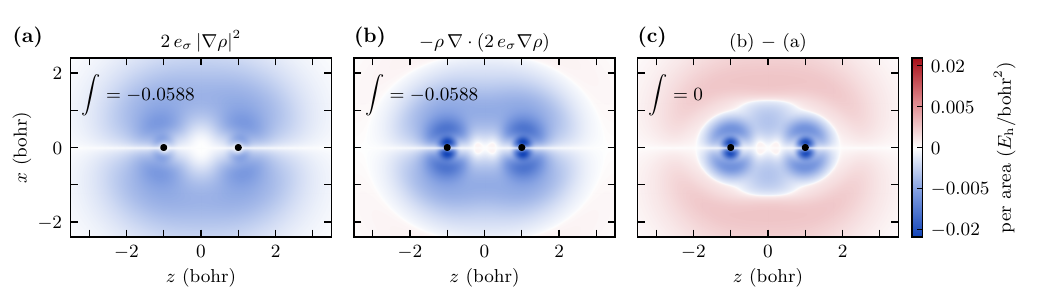}
  \caption{The gradient term of the exchange--correlation matrix of H$_2$ (PBE, 6-31G, $R = 2.0$~bohr), contracted with
  the density matrix, in a plane through the nuclei. (a) Integrand of the gradient term of eq~\ref{eq:vxcmatrix}, the
  derivative of the sum. (b) Integrand of the second term of eq~\ref{eq:vxcgga}, the potential. (c) Their difference,
  $-\nabla\cdot(2\esig\,\rho\nabla\rho)$. All are multiplied by $\pi|x|$, so that their integrals over the plane are the
  values given (in $\Eh$); the factor makes the white line at $x = 0$, which is not a node of the density. The color
  scale is proportional to the square root of the magnitude.}
  \label{fig:twoforms}
\end{figure*}

In the continuum, eq~\ref{eq:vxcmatrix} and the matrix elements of the potential of eq~\ref{eq:vxcgga} are equal; an
integration by parts converts one into the other. On a grid they are not (Figure~\ref{fig:gradients}c).
Equation~\ref{eq:vxcmatrix} agrees with differences of two energies on every grid. The matrix obtained from the
potential deviates by $3\times10^{-3}\,\Eh$ on 12 radii and by $8\times10^{-5}\,\Eh$ on 24 radii. Figure~\ref{fig:twoforms} shows where the difference
comes from, for H$_2$. Contracted with the density matrix, the gradient term of eq~\ref{eq:vxcmatrix} has the integrand
$2\esig|\nabla\rho|^2$, and the second term of the potential the integrand $-\rho\,\nabla\cdot(2\esig\nabla\rho)$.
Both integrate to $-0.0588\,\Eh$, but the second contains second derivatives of the density, is concentrated at the
nuclei, and changes sign farther out. Their difference is a divergence. Its integral is zero, but its quadrature
is not: the two sums differ by $2\times10^{-9}\,\Eh$ with $50\times24$ grid points per atom and by
$7\times10^{-5}\,\Eh$ with $20\times8$ (Supporting Information). Both forms converge
to the same limit, but only eq~\ref{eq:vxcmatrix} is the derivative of the energy that is being minimized. The rule
is: \emph{first discretize, then differentiate}. It returns in Section~\ref{sec:forces}, where its consequences are
larger.

Further ingredients are handled in the same way. A spin-polarized calculation has two density matrices, and a library
returns five partial derivatives instead of two. A meta-GGA depends in addition on the kinetic energy density
$\tau_g = \tfrac12\sum_{\mu\nu}P_{\mu\nu}\,\nabla\chi_\mu\cdot\nabla\chi_\nu$, which is linear in $\mat{P}$ as well and
adds one term of the same form. Here the picture of the potential is in difficulty, because $\tau$ is not an explicit
functional of the density. The picture of the function is not: the derivative with respect to $\mat{P}$ exists, and it
is what programs compute.
\section{The Self-Consistent Calculation}
\label{sec:calculation}

\begin{figure}
  \includegraphics{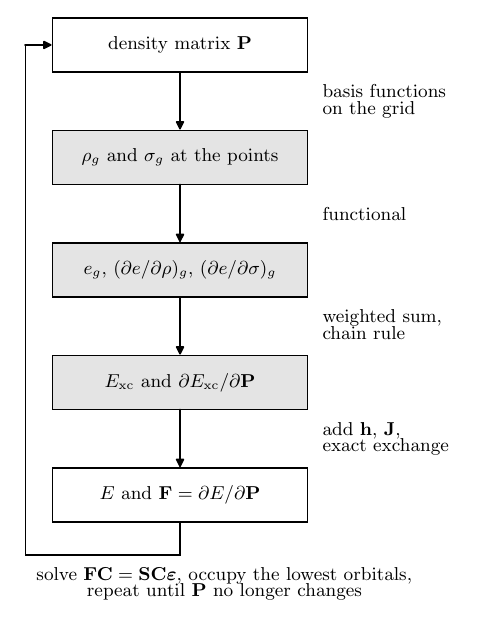}
  \caption{One cycle of a Kohn--Sham calculation. The shaded steps are specific to density functionals; the rest is
  the Hartree--Fock--Roothaan procedure. The cycle is repeated until $\mat{P}$ no longer changes.}
  \label{fig:scheme}
\end{figure}

With eqs~\ref{eq:energy}, \ref{eq:excsum}, \ref{eq:fock}, and~\ref{eq:vxcmatrix} the calculation is complete
(Figure~\ref{fig:scheme}). One function returns the energy for a given density matrix and, with it, the derivative
$\mat{F} = \partial E/\partial\mat{P}$. A loop solves $\mat{F}\mat{C} = \mat{S}\mat{C}\bm{\varepsilon}$, builds a new
density matrix from the orbitals of lowest $\varepsilon$, and repeats this until the density matrix no longer changes.
The part that is specific to a density functional consists of three steps per cycle: the density and its gradient at
the points, three numbers per point from the functional, and two weighted sums.

For helium with the LDA the loop starts from $\mat{P} = 0$. The energies of the following density matrices are
$-2.6882$, $-2.8097$, $-2.8246$, $-2.82643$, \dots, and after 26 cycles the density matrix is converged to $10^{-11}$
at $E = -2.82669774\,\Eh$. Production programs accelerate the convergence, but they evaluate the same function and the
same derivative.

Is this the function that production programs evaluate? When PySCF~2.14\cite{pyscf2020} is given the points and
weights of our grid, the energies of the two programs agree to $3\times10^{-14}\,\Eh$ for 105 combinations of system,
basis set, method, and grid, including grids of only 320 points. When each program uses a fine grid of its own (ours with $60\times30$ points per atom), the
energies differ by up to $10^{-9}\,\Eh$. This is no error of either program: two grids define two different functions
of $\mat{P}$.

The comparison with ORCA~6.1\cite{orca2025} adds a second lesson. Its Hartree--Fock and LDA energies agree with ours
to $5\times10^{-9}\,\Eh$, but its PBE and PBE0 energies are lower by 1--$2\times10^{-6}\,\Eh$. Our program uses the parameters $\beta$ and $\mu$ of PBE with the 16 digits of Libxc. If it
uses the slightly different values $\beta = 0.066725$ and $\mu = 0.21952$ instead, it reproduces the energies of ORCA to
$2\times10^{-9}\,\Eh$. This test suggests that the two programs evaluate two slightly different functions $e(\rho,\sigma)$ under
the same name. Differences of a microhartree between
programs are common for this reason. They do not matter for the chemistry of these systems, but they limit how far one program can be used to test
another. All energies are in the Supporting Information, together with the input and output files of both programs.
\section{Nuclear Gradients}
\label{sec:forces}

\subsection{Orbital Response}

The energy of a converged calculation is the function of eq~\ref{eq:function} at the density matrix that makes it
stationary, $E_\mathrm{SCF}(\mat{R}) = E(\mat{P}(\mat{R});\mat{R})$. Its derivative with respect to a coordinate $R_A$
of nucleus $A$, the nuclear gradient $G_A = \dd E_\mathrm{SCF}/\dd R_A$, has two parts; the force on the nucleus is
$-G_A$.
\begin{equation}
  \frac{\dd E_\mathrm{SCF}}{\dd R_A} = \Bigl(\pd{E}{R_A}\Bigr)_{\!\mat{P}}
    + \sum_{\mu\nu}F_{\mu\nu}\,\frac{\dd P_{\mu\nu}}{\dd R_A} .
  \label{eq:total}
\end{equation}
The second part seems to require the response of the orbitals to the displacement. It does not. The energy is
stationary with respect to all changes of the orbitals that keep them orthonormal. The only change that counts is the
one that keeps the orbitals orthonormal when the overlap matrix changes, and the second part becomes (Supporting
Information)
\begin{equation}
  -\sum_{\mu\nu}W_{\mu\nu}\,\pd{S_{\mu\nu}}{R_A} , \qquad
  W_{\mu\nu} = 2\sum_i^\mathrm{occ}\varepsilon_i\,C_{\mu i}C_{\nu i} ,
  \label{eq:pulay}
\end{equation}
which contains the orbitals of the undisplaced molecule only.\cite{pulay1969}

\begin{figure*}
  \includegraphics[width=\textwidth]{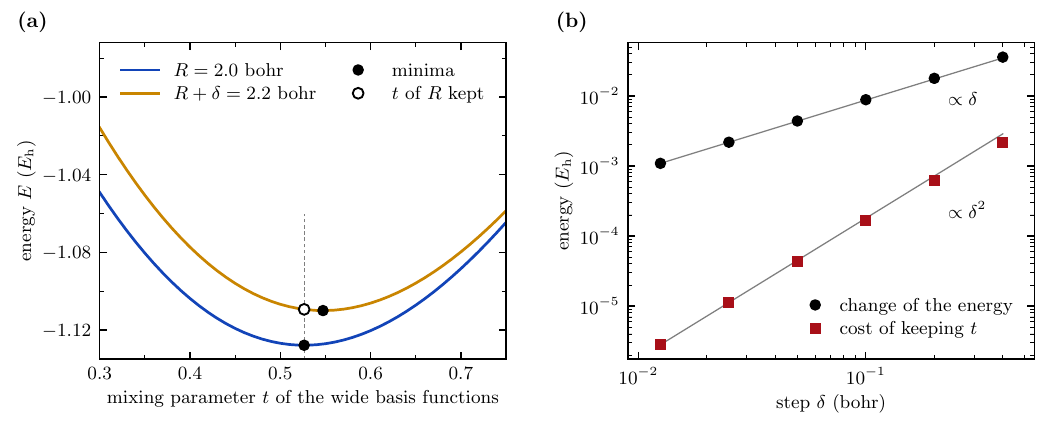}
  \caption{H$_2$ with PBE in the 6-31G basis. (a) Energy as a function of the mixing parameter $t$ of the two wide basis
  functions (orbital coefficients proportional to $(1-t, t, 1-t, t)$ before normalization), at two distances. Filled circles: the minima. Open circle: $t$ kept at its value for $R$, orbital
  renormalized at $R+\delta$. (b)
  The change of the energy between the two minima is proportional to the step $\delta$, because the gradient at
  $R = 2.0$~bohr is not zero (at the equilibrium distance it would be proportional to $\delta^2$ as well); the cost of
  keeping $t$ is proportional to $\delta^2$. The gray lines have the slopes 1 and 2.}
  \label{fig:relax}
\end{figure*}

Figure~\ref{fig:relax} shows what stationarity means here. When the nuclei of H$_2$ move from $R = 2.0$~bohr to
$R+\delta$, the best orbital changes. The old density matrix cannot simply be kept, because the overlap matrix changes and the old
coefficients no longer give a normalized orbital. But if the orbital keeps its
mixing parameter and is only renormalized, the energy is higher than at the new minimum by
only $1.7\times10^{-4}\,\Eh$ for $\delta = 0.1$~bohr and by $4.4\times10^{-5}\,\Eh$ for $\delta = 0.05$~bohr. Halving
the step divides this cost by four, while the change of the energy itself is halved. A quantity that is quadratic in
the step does not contribute to the first derivative. The renormalization does. It changes the coefficients by
$\dd\mat{c} = -\tfrac12\,\mat{c}\,(\mat{c}^T\dd\mat{S}\,\mat{c})$, and eq~\ref{eq:dE} with
$\mat{F}\mat{c} = \varepsilon\,\mat{S}\mat{c}$ gives
$4\,\dd\mat{c}^T\mat{F}\mat{c} = -2\,\varepsilon\,\mat{c}^T\dd\mat{S}\,\mat{c}$, which is eq~\ref{eq:pulay} for one
orbital. For H$_2$ it lowers the slope at fixed $\mat{P}$, $0.2113\,\Eh$/bohr, to $0.0872\,\Eh$/bohr.

\subsection{Dependence on the Nuclear Positions}

What remains is the partial derivative of the energy function at fixed $\mat{P}$. One has to list everything in
$E(\mat{P};\mat{R})$ that depends on the position of a nucleus: the repulsion between the nuclei; the attraction of
the electrons to this nucleus, whose derivative at fixed basis functions is the Hellmann--Feynman
contribution to the gradient;\cite{feynman1939} and the centers of the basis functions in all integrals.\cite{pulay1969} These terms are
those of Hartree--Fock theory. In the sum $E_\xc = \sum_g w_g\,e(\rho_g,\sigma_g)$ three things depend on the position
of nucleus $A$:
\begin{enumerate}\setlength{\itemsep}{0pt}\setlength{\parskip}{0pt}
\item[(i)] the basis functions of atom $A$, whose values change at all grid points;
\item[(ii)] the grid points of atom $A$, which move with the nucleus through the density;
\item[(iii)] the weights of all points, because the cell functions depend on the positions of all nuclei.
\end{enumerate}
The derivative is
\begin{equation}
\begin{split}
  \Bigl(\pd{E_\xc}{R_A}\Bigr)_{\!\mat{P}}
  ={}& \sum_g w_g\Bigl[\erho\,\pd{\rho_g}{R_A} + \esig\,\pd{\sigma_g}{R_A}\Bigr] \\
   & + \sum_g \pd{w_g}{R_A}\,e_g .
\end{split}
  \label{eq:xcforce}
\end{equation}
The first line contains (i) and (ii), since $\rho_g$ and $\sigma_g$ change when the basis functions move and when the
point moves; the second line is (iii). The formulas are in the Supporting Information; programs that generate such derivatives
automatically keep the same three classes of terms apart.\cite{lehtola2026}

\begin{figure*}
  \includegraphics[width=\textwidth]{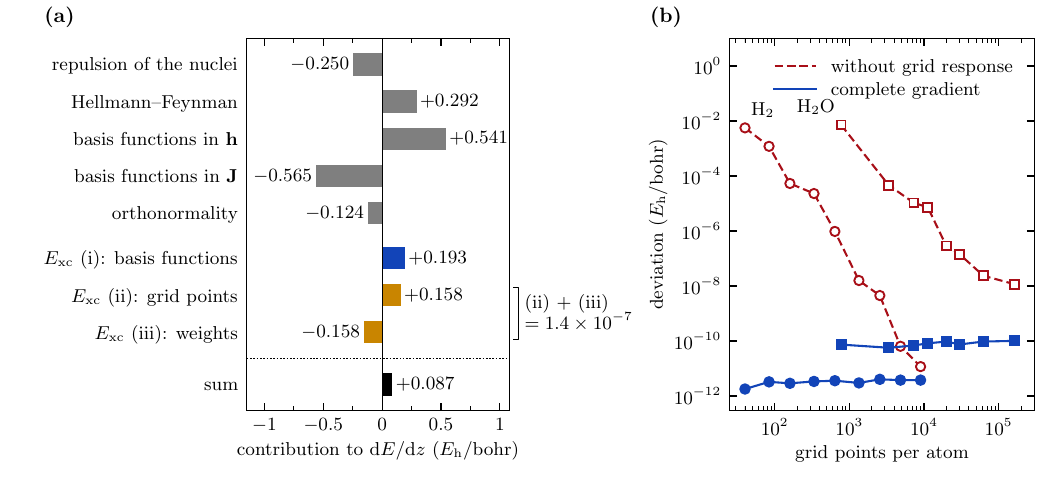}
  \caption{(a) All parts of the nuclear gradient $\dd E/\dd z$ for one nucleus of H$_2$ (PBE, 6-31G, $R = 2.0$~bohr,
  $50\times24 = 1200$ grid points per atom). The two contributions of the grid, (ii) and (iii), are as large as the
  contribution (i) of the basis functions and cancel almost completely. (b) Deviation of the analytic gradient from
  differences of energies on the same grid; it measures consistency, not convergence. Circles: H$_2$ (this work; component along the axis). Squares: H$_2$O (PBE, def2-SVP, PySCF; largest of the nine Cartesian components; total number of points divided by three). Red, dashed: gradient without the
  response of the grid, (ii) and (iii) omitted. Blue: complete gradient; its deviation is the accuracy of the difference quotient.}
  \label{fig:forces}
\end{figure*}

\begin{figure*}[t]
  \includegraphics[width=\textwidth]{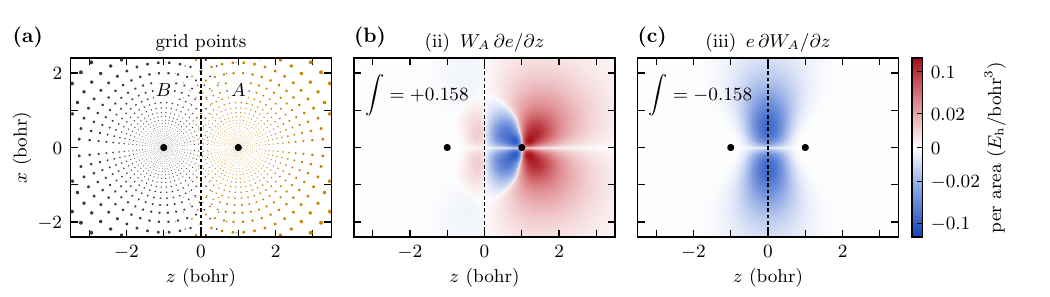}
  \caption{Where the two contributions of the grid arise, for the nucleus $A$ of H$_2$ in Figure~\ref{fig:forces}a, in a
  plane through the nuclei. (a) The grid points of the two atoms; the area of a dot is proportional to the weight of the
  point divided by $2\pi|x|$, so that the points of one atom fade out in the cell of the other. Dashed: the boundary
  $W_A = 1/2$. (b, c) The integrands of contributions (ii) and (iii) in the continuum, multiplied by $\pi|x|$ and colored as in Figure~\ref{fig:twoforms}; their integrals are the contributions in $\Eh$/bohr. On a finite grid, (iii) contains a further part that cancels only in the exact integral (see the text).}
  \label{fig:gridmap}
\end{figure*}

Figure~\ref{fig:forces}a shows all parts for H$_2$. The three exchange--correlation contributions are $0.193$,
$0.158$, and $-0.158\,\Eh$/bohr. The two contributions of the grid are individually as large as that of the basis
functions, and they cancel almost completely: their sum is $1.4\times10^{-7}\,\Eh$/bohr. The value of an exact integral does not depend on how space is divided among the atoms or on where the points of the
quadrature lie, and Figure~\ref{fig:gridmap} shows how this works out. With the cell function $W_A$ of atom $A$,
contribution (ii) is the integral of $W_A\,\partial e/\partial z$, the change of $e$ along $z$ within the cell of $A$,
and contribution (iii) is the integral of $e\,\partial W_A/\partial z$, which is concentrated near the boundary between
the cells (Supporting Information). Their sum is the integral of the derivative $\partial(W_A e)/\partial z$ and
therefore zero if the integrals are exact. On a finite grid, (ii)
and (iii) together are the change of the quadrature error caused by moving the points and changing the weights, with
the integrand held fixed in space. This is small if the grid is good, but it is not zero, and it depends on how the points are divided between radii and
directions. On a coarse grid it also contains a part that Figure~\ref{fig:gridmap} does not show, because the
weights at the points of both atoms change with the nucleus: with $20\times8$ points per atom this part,
$-5.6\times10^{-5}\,\Eh$/bohr, decides even the sign of (ii) + (iii) (Supporting Information).

\subsection{Analytic Gradients and Energy Differences}

There are thus two ways to obtain the gradient. One can differentiate the integral for $E_\xc$ and evaluate the result on
the grid; this gives contribution (i) alone. Or one can differentiate the sum of eq~\ref{eq:excsum}, which is the
energy that the program computes; this gives (i), (ii), and (iii). The second way is the rule of
Section~\ref{sec:gradients}: first discretize, then differentiate. The contributions (ii) and (iii) together are
called the response of the grid, and (iii) alone the weight derivatives.\cite{jgp1993,baker1994}

Figure~\ref{fig:forces}b compares both derivatives with differences of energies. In each displaced molecule the grid
is built by the same rule, so that its points move with the nuclei. The complete derivative agrees with
the differences on every grid, to a few $10^{-12}\,\Eh$/bohr for H$_2$, even with 40 points per atom. This is the
meaning of ``the derivative of the computed energy''. Without the response of the grid the deviation is
$6\times10^{-3}\,\Eh$/bohr with 40 points per atom and $5\times10^{-5}$ with 160 points. Along this sequence of grids
it falls below $10^{-8}$ only with 2560 points per atom; with another division between radii and directions, 1600
points suffice (Supporting Information). The same holds for a general molecule in a production program. For water with PBE in the
def2-SVP basis\cite{def2svp2005} in PySCF, the default gradient deviates by $7\times10^{-6}\,\Eh$/bohr on the
default grid (level 3) and by $7\times10^{-3}\,\Eh$/bohr on the coarsest grid (level 0). With the attribute \code{grid\_response}, which
adds the missing terms, the deviation is $10^{-10}\,\Eh$/bohr on every grid.

Agreement with differences of energies on the same grid shows that a gradient is the derivative of the computed
energy. It does not show that the grid is good enough. With $20\times8 = 160$ points per atom the complete gradient
of H$_2$ is $0.087012\,\Eh$/bohr and the gradient without the response of the grid $0.087065\,\Eh$/bohr, whereas the
converged value (9000 points per atom and more) is $0.087169\,\Eh$/bohr. Here the incomplete gradient happens to lie
closer to the converged value, but it is not the derivative of the energy that the program computes. The two checks
answer two questions: differences of energies on one grid test the implementation, and refining the grid tests the
grid.

\begin{figure}
  \includegraphics{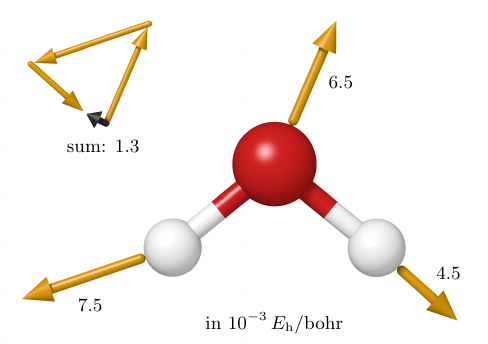}
  \caption{Water (PBE, def2-SVP) on the coarsest grid of PySCF, level 0 with 2328 points; the leftmost squares of
  Figure~\ref{fig:forces}b. Arrows: the complete force on each nucleus minus the force without the response of the
  grid, that is, the part that the default gradient leaves out. The numbers are the magnitudes of these vectors in
  $10^{-3}\,\Eh$/bohr; their components perpendicular to the plane of the nuclei, at most 0.15, are not shown. Top
  left: joined head to tail, the three arrows do not close. The gap (dark) is their sum: by this much the forces
  without the response of the grid fail to add up to zero.}
  \label{fig:water}
\end{figure}

The sum of the forces on all nuclei is a second symptom. For the complete derivative it is zero exactly, because a
displacement of all nuclei by the same vector moves the basis functions and the grid rigidly. Without the response of
the grid it is the quadrature of an integral that is zero, but not the number zero: $1.3\times10^{-3}\,\Eh$/bohr for
water on the coarsest grid (Figure~\ref{fig:water}) and $7\times10^{-7}$ on the default grid. On the coarsest grid the parts of the forces that are left out have 24 to 31\% of the
magnitude of the complete forces; at the hydrogen atoms they point outward, roughly along the bonds. A geometry
optimized without the response of the grid therefore need not be a stationary point of the computed energy. In H$_2$ the sum vanishes by inversion symmetry and shows nothing.

\subsection{Grid Response in Practice}

Whether the response of the grid is included by default differs among programs. PySCF~2.14 and Molpro leave the
weight derivatives out unless they are requested; GAMESS includes them (Supporting Information). The terms were recognized in the early work on analytic gradients with numerical
quadrature,\cite{fournier1990,delley1991,jgp1993} and their
effect has been examined for gradients,\cite{baker1994} second
derivatives,\cite{johnsonfrisch1993,johnsonfrisch1994} numeric atom-centered orbitals,\cite{shang2020} periodic systems, where for a lattice constant they do not vanish even on an infinitely dense grid,\cite{hirata2022} and recently for meta-GGA functionals, where leaving them out on a coarse grid changes the gradient by up to
$9\times10^{-3}\,\Eh$/bohr.\cite{lehtola2026}

With the default grids of today the missing terms are often harmless: a deviation of $7\times10^{-6}\,\Eh$/bohr (water, default grid of PySCF) is far
below the thresholds that are usual in geometry optimizations (about $10^{-4}\,\Eh$/bohr). Three situations are
different. First, coarse grids, which are attractive for large systems and long simulations, give deviations of
$10^{-4}$ to $10^{-2}\,\Eh$/bohr (Figure~\ref{fig:forces}b). Second, whenever forces are processed further (differentiated numerically for vibrational
frequencies, or integrated in molecular dynamics), the result inherits the inconsistency between the energy and its
supposed derivative. Third, in the development of a program, the comparison of gradients with differences of energies can
be passed only to the accuracy of the grid, so that small errors of the implementation remain hidden. With the
complete derivative this test is sharp on the coarsest grid, which is also the cheapest.
\section{Machine-Learned Functionals}
\label{sec:networks}

To the program a semilocal functional of a closed-shell density (here a GGA without spin polarization) is a rule that turns the two numbers $\rho$ and $\sigma$ at a point into the three numbers
$e$, $\partial e/\partial\rho$, and $\partial e/\partial\sigma$ (Figure~\ref{fig:scheme}). Whatever provides these
three numbers can be used. Machine-learned functionals replace the formula by a neural network that takes local
ingredients of the same kind, and in some cases further ones.\cite{nagai2020,dm21,skala2025} The smallest possible
example shows that such a functional needs no new theory.

The exchange energy of PBE is that of the LDA times an enhancement factor,\cite{pbe1996}
\begin{equation}
\begin{split}
  e_x(\rho,\sigma) &= -C_x\,\rho^{4/3}\,F_x(s) , \\
  s &= \sqrt{\sigma}\,/\,\bigl[2(3\pi^2)^{1/3}\rho^{4/3}\bigr] , \\
  F_x^\mathrm{PBE}(s) &= 1 + \kappa - \frac{\kappa}{1+\mu s^2/\kappa} .
\end{split}
  \label{eq:pbex}
\end{equation}
We replace the formula for $F_x$ by a network with one hidden layer of two units,
\begin{equation}
\begin{split}
  F_x^\mathrm{net}(s) &= c + \sum_{j=1}^{2} v_j\,g(w_j s + b_j) , \\
  g(t) &= 1/(1+\mathrm{e}^{-t}) ,
\end{split}
  \label{eq:net}
\end{equation}
which has seven parameters $\mat{p}$: $c$ and, for each unit, $w_j$, $b_j$, and $v_j$. The partial derivatives that the program
asks for follow from the chain rule (Supporting Information). For a network of realistic size they are generated by
automatic differentiation,\cite{baydin2018} which applies the same rule mechanically.

\begin{figure}
  \includegraphics{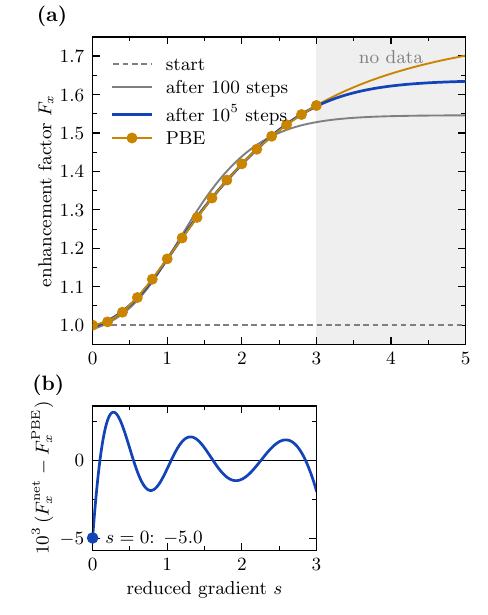}
  \caption{A network with seven parameters learns the enhancement factor of PBE exchange. (a) The network at the
  start, after 100 steps, and after $10^5$ steps of gradient descent; the points are the reference data (every
  second point is shown) on $0 \le s \le 3$; the line is the formula. Beyond $s = 3$ (shaded) the network has no
  data. (b) Deviation $F_x^\mathrm{net}-F_x^\mathrm{PBE}$ of the trained network on the interval of the data; it is largest at $s = 0$ (dot), where the network has the slope 0.065 and the formula the slope zero.}
  \label{fig:network}
\end{figure}

To give the network something to learn, we take the enhancement factor of PBE at the 31 values
$s_i = 0, 0.1, \dots, 3$ as reference data and minimize the sum of the squared deviations by gradient descent,
\begin{equation}
\begin{split}
  D(\mat{p}) &= \sum_i\bigl[F_x^\mathrm{net}(s_i;\mat{p}) - F_x^\mathrm{PBE}(s_i)\bigr]^2 , \\
  \mat{p} &\leftarrow \mat{p} - \eta\,\partial D/\partial\mat{p} .
\end{split}
  \label{eq:training}
\end{equation}
$D$ is again an ordinary function of finitely many numbers, now of the seven parameters; no energy of a molecule enters this fit. Starting from $F_x = 1$, the
exchange of the LDA, $D$ falls from 3.75 to $7.7\times10^{-5}$ in $10^5$ steps (Figure~\ref{fig:network}), and the
trained network deviates from the formula by at most 0.005 on the interval of the data, $0 \le s \le 3$.

The trained network is now used in place of the exchange formula of PBE. The program is not modified. It receives a
different rule and returns energies, the Kohn--Sham matrix, and nuclear gradients as before, and they pass the tests as before:
$\mat{F}$ agrees with difference quotients of the energy to $7\times10^{-10}\,\Eh$ and the gradients to
$3\times10^{-12}\,\Eh$/bohr. The energies of He and H$_2$ differ from those of PBE by 0.3--0.9~m$\Eh$; we return to
the reason below.

What if the network were trained on energies of molecules instead? This requires the
derivative of a converged energy with respect to a parameter $p_k$. It is given by eq~\ref{eq:total} with $p_k$ in place of a
nuclear coordinate. The second part vanishes, because the overlap matrix does not depend on $p_k$. Only the explicit
dependence remains,
\begin{equation}
  \frac{\dd E_\mathrm{SCF}}{\dd p_k} = \Bigl(\pd{E}{p_k}\Bigr)_{\!\mat{P}} = \sum_g w_g\,\pd{e}{p_k}(\rho_g,\sigma_g) .
  \label{eq:dEdp}
\end{equation}
For helium the seven derivatives that are calculated in this way from one converged density matrix agree with
difference quotients of two complete calculations each to $6\times10^{-11}\,\Eh$. A loss function that contains
energies alone therefore needs no differentiation of the self-consistent field iterations: by the chain rule its derivative is
a weighted sum of terms of the form of eq~\ref{eq:dEdp}, one for each energy; for a sum of squared errors the weight is twice the error. Loss functions that
contain the density or other properties require the response of the density matrix.\cite{li2021,kasim2021,pyscfad2022}

The example leaves out what makes learned functionals difficult. A formula such as eq~\ref{eq:pbex} embodies knowledge
that a network does not have unless it is built in: $F_x^\mathrm{PBE}$ is exactly 1 for a uniform density and smooth
in $\sigma$, whereas the small network gives $F_x(0) = 0.995$ and has the slope 0.065 at $s = 0$. Because $s$ is
proportional to $\sqrt{\sigma} = |\nabla\rho|$, this slope makes
$\partial e_x/\partial\sigma = e_x^\mathrm{LDA}F_x'(s)\,s/(2\sigma)$ grow like $1/\sqrt{\sigma}$ where the gradient
of the density vanishes. The vector $2(\partial e/\partial\sigma)\nabla\rho$ in eq~\ref{eq:vxcmatrix} stays bounded,
but its limit depends on the direction from which $\nabla\rho$ approaches zero: there the energy density has a cusp,
like $|t|$ at $t = 0$. Our tests cannot see it. For $F_x(|t|)$ the two one-sided difference quotients at $t = 0$ are
$\pm0.065$, and the central quotient, the kind we use throughout, is exactly zero. No point of our grids has
$\nabla\rho = 0$ (the smallest $s$ is $3\times10^{-3}$), so the numbers above are not affected (Supporting Information). A network of $s^2$,
like the formula of PBE, is smooth at $s = 0$; building one makes a good exercise.

Nor is the network constrained
outside the range of its data. Beyond $s = 3$ it levels off at 1.64, whereas $F_x^\mathrm{PBE}$ rises toward 1.80
(Figure~\ref{fig:network}a), and these points matter. With
$F_x = (1-\lambda)F_x^\mathrm{PBE} + \lambda F_x^\mathrm{net}$, eq~\ref{eq:dEdp} gives the derivative of the energy
with respect to $\lambda$ at $\lambda = 0$ as the change of the exchange energy at the density of PBE. For H$_2$ at
$R = 1.4$~bohr it is 0.280~m$\Eh$, and 80\% of this derivative comes from the
points with $s > 3$, which hold 5\% of the electrons. The two converged energies differ by $1.3\times10^{-8}\,\Eh$ less: this is what relaxing the density gains, the
counterpart of the cost in Figure~\ref{fig:relax} (Supporting Information). The numerical behavior of a functional on the grid is part of its
quality,\cite{lehtolamarques2022} and constraints, ingredients, and training data are where the real work lies. The
mechanics, however, are those of the preceding sections.
\section{Practical Recommendations}
\label{sec:guidance}

\begin{enumerate}\setlength{\itemsep}{2pt}\setlength{\parskip}{0pt}
\item \emph{Test derivatives against differences of energies, and do it on a coarse grid.} A correct implementation of
  $\partial E/\partial P_{\mu\nu}$ and of the complete nuclear gradients passes this test on any grid, as long as the
  energy is smooth where it is tested and the self-consistent field stays on the same solution. A coarse grid makes the
  test fast, and it makes it sharp. Each check answers one question: differences test the derivatives, a second program on the same grid tests the energy, and a finer grid tests the quadrature. Nor does a central difference
  reveal a cusp in the functional itself (Section~\ref{sec:networks}). We use a step of $10^{-4}$ for elements of the density matrix and four-point
  difference quotients with steps of 0.001--0.002~bohr for nuclear positions, with the density matrix converged to
  $10^{-11}$.
\item \emph{A closed-shell GGA is specified by three numbers per point.} When a functional is connected to a program, the
  conventions have to match: energy per volume or per electron; the derivative with respect to $\sigma$ and not
  $|\nabla\rho|$; total or spin-resolved densities. A difference quotient of $e$ itself settles the first two. A convention for the density that is wrong in $e$ and in
  its derivatives alike passes this test; it shows only in the energy, against a known value or a second program.
\item \emph{Compare programs on the same function.} Two programs agree to all digits only with the same
  parametrization of the functional,\cite{vwn1980,pw1992} the same grid, and the same thresholds. With default
  settings, differences of $10^{-6}\,\Eh$ in total energies are normal.
\item \emph{Know whether your gradients include the response of the grid.} If they do not, they are not the derivative of
  the energy. In our examples the deviation is $7\times10^{-6}\,\Eh$/bohr for water on the default grid of PySCF and
  $7\times10^{-3}\,\Eh$/bohr on its coarsest grid (Figure~\ref{fig:forces}b). Switch the terms on for coarse grids, tight thresholds, and numerical
  differentiation of gradients.
\item \emph{Use the cheap warning signs.} The number of electrons on the grid, $\sum_g w_g\rho_g$, and the sum of
  the gradients over all nuclei cost nothing and warn of quadrature errors and missing terms. A small sum proves
  little: the gap in Figure~\ref{fig:water} is less than a fifth of the longest arrow; for water on the default grid of
  PySCF the sum is $7\times10^{-7}\,\Eh$/bohr, while single components deviate by $7\times10^{-6}\,\Eh$/bohr; and where symmetry forbids a net force, as in H$_2$, it vanishes anyway. For helium
  the grid of 12 radii holds 2.0015 electrons, that of 60 radii $2$ to $10^{-10}$.
\end{enumerate}

The formal theory is not replaced by this view. Functional calculus is the language in which approximations are
derived and exact conditions are stated, and it describes the limit that the sums approach as the grid is refined. But the two steps should
be kept apart: functional calculus leads to the function $e(\rho,\sigma)$, and from there on a calculation is ordinary
differential calculus, applied in the order \emph{first discretize, then differentiate}. New ingredients such as
exact exchange, the kinetic energy density, or a learned functional add terms to the function, not concepts.

\begin{suppinfo}
\begin{itemize}
\item Details of the integrals and the grid; derivations (stationarity for several orbitals, the orthonormality term
  of the forces, derivatives of the weights, derivatives of the network); the tables behind the figures; settings and
  results of the reference calculations with PySCF and ORCA (pages S-1 to \pageref{SI-last} of this preprint)
\item The Python program with its tests, the scripts that produce every number and every figure of this article, and
  the inputs and results of the reference calculations, at \url{https://github.com/ghasdeke/ks-dft-grid-calculus} (version 1.0.2)
\end{itemize}
\end{suppinfo}

\begin{acknowledgement}
The author was supported by the Deutsche Forschungsgemeinschaft (DFG, German Research Foundation)
under Project 535298924.
\end{acknowledgement}

\section*{Use of AI Tools}

The large language models Claude Opus 5.5 and Claude Fable 5.2 (Anthropic), operated as coding agents (Claude Code), were
used extensively in all stages of this work: in developing the presentation, in writing and testing the program, in running and evaluating
the calculations, in preparing the figures, and in drafting and revising the text of the article and of the Supporting
Information. Drafts of the manuscript were in addition reviewed with ChatGPT (OpenAI). The author directed the work
and takes full responsibility for its content. Every derivative in the program was tested against differences of
energies, and the energies were compared with PySCF and ORCA, as described in the Supporting Information.

\providecommand{\latin}[1]{#1}
\makeatletter
\providecommand{\doi}
  {\begingroup\let\do\@makeother\dospecials
  \catcode`\{=1 \catcode`\}=2 \doi@aux}
\providecommand{\doi@aux}[1]{\endgroup\texttt{#1}}
\makeatother
\providecommand*\mcitethebibliography{\thebibliography}
\csname @ifundefined\endcsname{endmcitethebibliography}
  {\let\endmcitethebibliography\endthebibliography}{}

% ================================================================ Supporting Information
\clearpage
\makeatletter
\setcounter{page}{1}\renewcommand{\thepage}{S-\arabic{page}}
\let\acs@manuscript\acs@manuscript@suppinfo\let\@title\SItitle\SImaketitle\clearpage
\makeatother
\setcounter{section}{0}\renewcommand{\thesection}{S\arabic{section}}
\setcounter{equation}{0}\renewcommand{\theequation}{S\arabic{equation}}
\setcounter{table}{0}\renewcommand{\thetable}{S\arabic{table}}
\setcounter{figure}{0}\renewcommand{\thefigure}{S\arabic{figure}}
\renewcommand*\citenumfont[1]{S#1}\renewcommand*\bibnumfmt[1]{(S#1)}
% float placement of the separately built Supporting Information (the defaults of the class)
\renewcommand{\topfraction}{0.7}\renewcommand{\floatpagefraction}{0.5}\renewcommand{\textfraction}{0.2}

\section{Files and Reproduction of the Results}

The program and all scripts are provided as files. They are not printed here.

\begin{center}
\begin{tabular}{ll}
  \toprule
  file & content \\
  \midrule
  \code{ksgrid.py}        & the program, about 300 lines; needs NumPy and SciPy \\
  \code{extras.py}        & fine radial grid for an atom, network functional, difference quotients \\
  \code{test\_ksgrid.py}  & tests of every derivative against difference quotients \\
  \code{make\_numbers.py} & every number quoted in the article and in this document \\
  \code{figures.py}       & all figures \\
  \code{molrender.py}     & ray tracer for the picture of water (Figure~10 of the article) \\
  \code{ref\_pyscf.py}    & the comparison with PySCF \\
  \code{ref\_orca.py}     & the comparison with ORCA \\
  \code{reference/}        & inputs and results of these comparisons \\
  \bottomrule
\end{tabular}
\end{center}

\medskip
\noindent Running \code{test\_ksgrid.py}, \code{make\_numbers.py}, and \code{figures.py} with Python reproduces the
tests, the numbers, and the figures. They take a few minutes on a laptop. A first check takes one second: in the
folder of the program,
\begin{center}
  \verb|python -c "import ksgrid as ks; print(ks.run(['He'], [0.0], 'LDA')[1].E)"|
\end{center}
prints the LDA energy of helium in the 6-31G basis on 60 radii, $-2.8266977407\,\Eh$ (Table~\ref{tab:energies}).
A second check tests a nuclear gradient against differences of energies; in Python,
\begin{verbatim}
  import ksgrid as ks, extras as ex
  a = (['H', 'H'], [-1.0, 1.0], 'PBE'); c, r = ks.run(*a, nr=20, na=8)
  print(ks.gradient(c, r)['total'])
  print(ex.gradient_from_energies(*a, nr=20, na=8))
\end{verbatim}
prints the pair $(-0.08701154, 0.08701154)\,\Eh$/bohr twice: the complete analytic gradient $\dd E/\dd z$ for the two
nuclei of H$_2$ and its four-point difference quotient from energies, on the coarse grid of Table~\ref{tab:forceparts}.
The forces are the negatives. The results in the article were
obtained with Python 3.12, NumPy 2.5, and SciPy 1.18; the reference calculations with PySCF 2.14.0 and ORCA 6.1.1.
The program and the scripts are also available under the MIT license at
\url{https://github.com/ghasdeke/ks-dft-grid-calculus}; version 1.0.2 is the one described here.

\section{Helium on Twelve Radii}

Table~\ref{tab:twelve} lists the points of Figure~1 of the article, and Table~\ref{tab:matrices} the matrices of the
LDA calculation for helium that are discussed in Section~4 of the article. The last three columns of
Table~\ref{tab:twelve} answer three questions. Point 9 contributes almost nothing to the energy and yet has the largest
partial derivative, because of its weight; per added electron (last column) the energy changes most at the nucleus.
A check with the table: for the exchange of the LDA,
$\rho_g\,\partial E_x/\partial\rho_g = \tfrac43\,w_g\,e_x(\rho_g)$ at every point.

\begin{table}
  \caption{Exchange Energy of Helium as a Sum over Twelve Radii$^a$}
  \label{tab:twelve}
  \begin{tabular}{rrrrrrr}
    \toprule
    $g$ & $r_g$ & $w_g$ & $\rho_g$ & $w_g\,e_x(\rho_g)$ & $\partial E_x/\partial\rho_g$ & $(1/w_g)\,\partial E_x/\partial\rho_g$ \\
    \midrule
     1 & 0.0147 &    0.0001 & 2.81594 & $-0.00024$ & $-0.00011$ & $-1.39059$ \\
     2 & 0.0608 &    0.0029 & 2.62361 & $-0.00783$ & $-0.00398$ & $-1.35818$ \\
     3 & 0.1438 &    0.0273 & 1.97687 & $-0.04994$ & $-0.03368$ & $-1.23590$ \\
     4 & 0.2755 &    0.1542 & 1.18306 & $-0.14254$ & $-0.16065$ & $-1.04150$ \\
     5 & 0.4764 &    0.7025 & 0.58112 & $-0.25162$ & $-0.57731$ & $-0.82176$ \\
     6 & 0.7849 &    2.9580 & 0.20026 & $-0.25596$ & $-1.70420$ & $-0.57613$ \\
     7 & 1.2741 &   12.6546 & 0.04204 & $-0.13664$ & $-4.33320$ & $-0.34242$ \\
     8 & 2.0989 &   60.0604 & 0.00363 & $-0.02477$ & $-9.09186$ & $-0.15138$ \\
     9 & 3.6303 &  353.0946 & 0.00002 & $-0.00012$ & $-9.11733$ & $-0.02582$ \\
    10 & 6.9526 & 3078.2164 & $1.4\times10^{-14}$ & $-7.9\times10^{-16}$ & $-0.07363$ & $-0.00002$ \\
    \midrule
       &        &           &         & $-0.86966$ &            &            \\
    \bottomrule
  \end{tabular}

  \raggedright\footnotesize $^a$Density of the LDA calculation for helium in the 6-31G basis that was converged on 60 radii,
  $P_{11} = 0.66344961$, $P_{12} = 0.61065431$, $P_{22} = 0.56206030$; only the exchange energy is summed on the twelve
  radii. Atomic units: $r_g$ in bohr, $w_g$ in
  bohr$^3$, $\rho_g$ in bohr$^{-3}$, $w_g e_x$ and the last column in $\Eh$, $\partial E_x/\partial\rho_g$ in
  $\Eh\,$bohr$^3$. Two further points at 16.5 and 67.8~bohr contribute nothing. The last line is the sum of the column.
\end{table}

\begin{table}
  \caption{Matrices of the LDA Calculation for Helium (6-31G, 60 Radii) in $\Eh$}
  \label{tab:matrices}
  \begin{tabular}{lrrr}
    \toprule
    & \multicolumn{1}{c}{11} & \multicolumn{1}{c}{12} & \multicolumn{1}{c}{22} \\
    \midrule
    $\mat{h}$                                         & $-1.879626$ & $-1.546409$ & $-1.295190$ \\
    $\mat{J}$                                         & $2.435466$  & $1.310282$  & $1.461150$  \\
    $\mat{V}^\xc$                                     & $-0.835820$ & $-0.417016$ & $-0.396079$ \\
    $\mat{F} = \mat{h} + \mat{J} + \mat{V}^\xc$        & $-0.279979$ & $-0.653144$ & $-0.230118$ \\
    $\partial E/\partial P_{\mu\nu}$ from two energies & $-0.279979$ & $-0.653144$ & $-0.230118$ \\
    \bottomrule
  \end{tabular}
\end{table}

In the double sums of the energy, $P_{\mu\nu}$ and $P_{\nu\mu}$ are treated as separate variables. In the test with two
energies both are changed together, each by half the step, so that the difference quotient is the element
$F_{\mu\nu}$ of the symmetric matrix. The elements of $\mat{F}$ are not zero at the minimum of the energy. A change of
a single element of $\mat{P}$ is not a change of the orbital; it changes the number of electrons,
$\sum_{\mu\nu}P_{\mu\nu}S_{\mu\nu}$. Along normalized orbitals the slope vanishes (Figure~3 of the article).

\emph{The shell test of Figure~2c.} The density of the converged LDA calculation (6-31G, 60 radii) is evaluated on
4000 equally spaced radii between 0 and 10~bohr (the midpoints of the intervals), and the exchange energy is summed on
these radii. The shell is a Gaussian in $r$, $g(r) \propto \exp[-(r-r_0)^2/(2b^2)]$ with $r_0 = 1$~bohr and
$b = 0.08$~bohr, normalized to one electron on the same radii. Adding $\epsilon$ electrons means replacing $\rho$ by
$\rho+\epsilon g$; the prediction is $\epsilon\sum_k w_k\,v_x(r_k)\,g(r_k)$. Figure~4b uses the same construction
with the PBE density on 5000 radii, shells of width $b = 0.05$~bohr at $r_0$ between 0.3 and 3~bohr, and
$\epsilon = \pm10^{-5}$ for the difference quotient.

\section{Basis Functions and Integrals}

All nuclei lie on the $z$ axis, and all basis functions are contracted s-type Gaussians,
$\chi_\mu(\vr) = \sum_k d_{k\mu}\exp(-a_k|\vr-\mat{R}_\mu|^2)$. For two primitive functions with the exponents $a$
and $b$ at the centers $\mat{A}$ and $\mat{B}$ let $p = a+b$, $m = ab/p$, $K = \exp(-m|\mat{A}-\mat{B}|^2)$, and
$\mat{P} = (a\mat{A}+b\mat{B})/p$. The integrals over unnormalized primitives are\cite{SI-boys1950,SI-szabo1996}
\begin{align}
  S &= K\,(\pi/p)^{3/2} , &
  T &= m\,(3-2m|\mat{A}-\mat{B}|^2)\,S , \\
  V_C &= -Z_C\,\frac{2\pi}{p}\,K\,F_0\bigl(p|\mat{P}-\mat{R}_C|^2\bigr) , &
  (ab|cd) &= \frac{2\pi^{5/2}}{pq\sqrt{p+q}}\,K_{ab}K_{cd}\,F_0\Bigl(\frac{pq}{p+q}|\mat{P}-\mat{Q}|^2\Bigr) ,
\end{align}
with the Boys function $F_n(t) = \int_0^1u^{2n}\exp(-tu^2)\,\dd u$ and $F_0' = -F_1$. The derivatives of these
integrals with respect to the position of the first center, which the forces need, follow by differentiating $K$ and
$\mat{P}$; they are implemented in the function \code{integrals} and tested against differences in
\code{test\_ksgrid.py}. The basis sets STO-3G,\cite{SI-sto3g1969} 6-31G,\cite{SI-g631g1972} and
6-311G\cite{SI-g6311g1980} for H and He are stored in the program, with the same parameters as in PySCF. For H in
6-31G these are the exponents 18.7311370, 2.8253937, and 0.6401217 with the contraction coefficients 0.03349460,
0.23472695, and 0.81375733, and the exponent 0.1612778 of the second function. These are the values of version 0 of 6-31G in the Basis Set
Exchange;\cite{SI-bse2019} version 1 gives more digits (for example 18.73113696) and a second exponent, 2.825394365, that differs in the seventh digit. With version 1,
the reference gradient of Table~\ref{tab:division} becomes $0.087168786$ instead of $0.087168789\,\Eh$/bohr, and the
energy of H$_2$ changes by $8\times10^{-11}\,\Eh$.

\section{The Grid}

Every atom carries $n_r$ radii and $n_\theta$ polar angles. The radii are the points of the Gauss--Chebyshev
quadrature of the second kind, $x_i = \cos(i\pi/(n_r+1))$, mapped to $r_i = (1+x_i)/(1-x_i)$ bohr, as proposed by
Becke;\cite{SI-becke1988grid} the radial weights are
$w^\mathrm{rad}_i = [\pi/(n_r+1)]\,\sin[i\pi/(n_r+1)]\,[2/(1-x_i)^2]\,r_i^2$; they contain the derivative
$\dd r/\dd x = 2/(1-x)^2$ of the mapping and the factor $r^2$. The polar angles are the points of the
Gauss--Legendre quadrature in $\cos\theta$. Because the density of a linear molecule with s functions does not depend
on the angle about the axis, this angle is integrated exactly and contributes the factor $2\pi$ to the weights; a
point of the grid is given by its distance $x$ from the axis and its coordinate $z$. For a single atom one direction
is sufficient, and the angular factor is $4\pi$.

Space is divided among the atoms with the cell functions of Becke,\cite{SI-becke1988grid} without an adjustment for the
sizes of the atoms. With $r_A = |\vr-\mat{R}_A|$ and $\mu_{AB} = (r_A-r_B)/R_{AB}$,
\begin{gather}
  s(\mu) = \tfrac12\bigl[1-f(f(f(\mu)))\bigr] , \qquad f(\mu) = \tfrac32\mu-\tfrac12\mu^3 , \\
  p_A(\vr) = \prod_{B\ne A}s(\mu_{AB}) , \qquad W_A(\vr) = \frac{p_A(\vr)}{\sum_B p_B(\vr)} .
\end{gather}
The weight of point $g$ of atom $A$ is $w_g = W_A(\vr_g)\,w^\mathrm{rad}_g\,w^\mathrm{ang}_g$.

\section{Stationarity for Several Orbitals}

Let $\mat{C}$ be the matrix of the coefficients of the $N$ occupied orbitals, so that $\mat{P} = 2\mat{C}\mat{C}^T$
and $\mat{C}^T\mat{S}\mat{C} = \mat{1}$. With the symmetric matrix $\mat{F} = \partial E/\partial\mat{P}$, a change
$\dd\mat{C}$ changes the energy by
\begin{equation}
  \dd E = \sum_{\mu\nu}F_{\mu\nu}\,\dd P_{\mu\nu} = 4\,\mathrm{Tr}\bigl[\dd\mat{C}^T\mat{F}\mat{C}\bigr] .
  \label{eq:sdE}
\end{equation}
The constraints are taken into account with a symmetric $N\times N$ matrix $\bm{\Lambda}$ of multipliers,
$L = E - 2\,\mathrm{Tr}[\bm{\Lambda}(\mat{C}^T\mat{S}\mat{C}-\mat{1})]$, and
$\dd L = 4\,\mathrm{Tr}[\dd\mat{C}^T(\mat{F}\mat{C}-\mat{S}\mat{C}\bm{\Lambda})]$ vanishes for all $\dd\mat{C}$ if
$\mat{F}\mat{C} = \mat{S}\mat{C}\bm{\Lambda}$. The energy and $\mat{P}$ do not change when the occupied orbitals are
transformed among themselves by an orthogonal matrix. This freedom is used to make $\bm{\Lambda}$ diagonal, which
gives $\mat{F}\mat{C} = \mat{S}\mat{C}\bm{\varepsilon}$.

\section{The Energy-Weighted Density Matrix}

Let a prime denote the derivative with respect to a nuclear coordinate. From eq~\ref{eq:sdE} and
$\mat{F}\mat{C} = \mat{S}\mat{C}\bm{\varepsilon}$,
\begin{equation}
  \sum_{\mu\nu}F_{\mu\nu}P'_{\mu\nu} = 4\,\mathrm{Tr}\bigl[\mat{C}'^T\mat{F}\mat{C}\bigr]
  = 4\,\mathrm{Tr}\bigl[\mat{C}'^T\mat{S}\mat{C}\bm{\varepsilon}\bigr] .
\end{equation}
The orbitals remain orthonormal, $\mat{C}'^T\mat{S}\mat{C} + \mat{C}^T\mat{S}'\mat{C} + \mat{C}^T\mat{S}\mat{C}' = 0$.
Because $\bm{\varepsilon}$ is diagonal, the first and the third term contribute equally to the trace with
$\bm{\varepsilon}$, so that $2\,\mathrm{Tr}[\mat{C}'^T\mat{S}\mat{C}\bm{\varepsilon}] =
-\mathrm{Tr}[\mat{C}^T\mat{S}'\mat{C}\bm{\varepsilon}]$ and
\begin{equation}
  \sum_{\mu\nu}F_{\mu\nu}P'_{\mu\nu} = -2\sum_i^\mathrm{occ}\varepsilon_i\,\mat{c}_i^T\mat{S}'\mat{c}_i
  = -\sum_{\mu\nu}W_{\mu\nu}S'_{\mu\nu} , \qquad W_{\mu\nu} = 2\sum_i^\mathrm{occ}\varepsilon_iC_{\mu i}C_{\nu i} .
\end{equation}
No derivative of the orbitals is left. If the basis functions do not depend on the parameter that is varied, as for
a parameter of the functional, $\mat{S}' = 0$ and the whole term vanishes.

\section{The Two Forms of the Exchange--Correlation Matrix}

For basis functions that decay at large distances, an integration by parts of the second term of the potential gives
\begin{equation}
  \int\chi_\mu\chi_\nu\Bigl[\pd{e}{\rho} - \nabla\cdot\Bigl(2\pd{e}{\sigma}\nabla\rho\Bigr)\Bigr]\dd\vr
  = \int\Bigl[\pd{e}{\rho}\,\chi_\mu\chi_\nu + 2\pd{e}{\sigma}\,\nabla\rho\cdot\nabla(\chi_\mu\chi_\nu)\Bigr]\dd\vr .
\end{equation}
The quadrature of the right-hand side is the working equation of the article, which is the exact derivative of the
quadrature of the energy. The quadrature of the left-hand side is, in general, not the derivative of the energy that the
program computes on the grid; the two differ by the quadrature error of a divergence. Table~\ref{tab:potential} gives the numbers of Figure~4c of the
article. For the left-hand side, the potential of the atom was evaluated as
$v_\xc(r) = \partial e/\partial\rho - r^{-2}\,\dd[r^2\,2(\partial e/\partial\sigma)\rho']/\dd r$, with the
derivative of the bracket taken numerically (relative step $10^{-4}$).

\emph{H$_2$.} For Figure~5 of the article both sides of the equation are contracted with $P_{\mu\nu}$, which turns
$\chi_\mu\chi_\nu$ into $\rho$. The gradient terms then have the integrands $2\esig|\nabla\rho|^2$ and
$-\rho\,\nabla\cdot(2\esig\nabla\rho)$, whose difference is $-\nabla\cdot(2\esig\,\rho\nabla\rho)$. The divergence
was evaluated in cylindrical coordinates by central differences with the step $10^{-4}$~bohr; the step $10^{-5}$~bohr
changes the sums by less than $10^{-9}\,\Eh$. Density matrix of the converged calculation with $50\times24$ points per
atom (PBE, 6-31G, $R = 2.0$~bohr). On the grid of $50\times24$ points per atom the two sums are $-0.05884169\,\Eh$ and
differ by $2\times10^{-9}\,\Eh$; on the grid of $20\times8$ points they are $-0.05883542$ and $-0.05876830\,\Eh$. Since errors of different elements could cancel in the contraction, we also compare the
elements themselves: the largest deviation of the matrix from difference quotients of $E_\xc$ is $7\times10^{-10}\,\Eh$ for the derivative of
the sum on both grids, and $1.0\times10^{-8}$ ($50\times24$) and $1.0\times10^{-4}\,\Eh$ ($20\times8$) for the
potential.

\begin{table}
  \caption{Two Forms of the Exchange--Correlation Matrix of Helium (PBE) on Grids of $n$ Radii$^a$}
  \label{tab:potential}
  \begin{tabular}{rccc}
    \toprule
    & & \multicolumn{2}{c}{largest deviation from two energies} \\
    \cmidrule(lr){3-4}
    $n$ & $E_\xc$ & derivative of the sum & potential, then quadrature \\
    \midrule
     8 & $-1.044744$ & $2\times10^{-10}$ & $4.8\times10^{-3}$  \\
    12 & $-1.054848$ & $2\times10^{-10}$ & $2.7\times10^{-3}$  \\
    16 & $-1.054016$ & $2\times10^{-10}$ & $8.4\times10^{-4}$  \\
    24 & $-1.054094$ & $2\times10^{-10}$ & $8.2\times10^{-5}$  \\
    32 & $-1.054093$ & $2\times10^{-10}$ & $5.8\times10^{-6}$  \\
    48 & $-1.054093$ & $2\times10^{-10}$ & $1.7\times10^{-8}$  \\
    64 & $-1.054093$ & $2\times10^{-10}$ & $1.7\times10^{-10}$ \\
    96 & $-1.054093$ & $2\times10^{-10}$ & $1.7\times10^{-10}$ \\
    \bottomrule
  \end{tabular}

  \raggedright\footnotesize $^a$In $\Eh$. Density matrix of the converged PBE calculation with 60 radii. ``Two
  energies'': difference quotient of $E_\xc$ on the same grid with the step $10^{-4}$; the deviation is the largest
  one among the three elements of the matrix. A deviation of $2\times10^{-10}$ is the accuracy of the difference
  quotient.
\end{table}

\section{Nuclear Gradients: Derivatives of the Density and the Weights}

\emph{Density.} A basis function depends on the difference between the position of the point and the position of its
center. The density at point $g$ therefore changes for two reasons when nucleus $A$ moves,
\begin{equation}
  \pd{\rho_g}{R_A} = -2\sum_{\mu\in A}\sum_\nu P_{\mu\nu}\,\Bigl(\pd{\chi_\mu}{R}\Bigr)_{\!g}\chi_\nu(\vr_g)
    \;+\; \delta_{A,A(g)}\,\Bigl(\pd{\rho}{R}\Bigr)_{\!g} .
\end{equation}
Here $\partial/\partial R$ on the right-hand side is the derivative with respect to the
corresponding coordinate of the point, and $A(g)$ is the atom to which point $g$ belongs. The first term is
contribution (i) of the article (the basis functions of atom $A$ move), the second is contribution (ii) (the points
of atom $A$ move through the density). For $\sigma = |\nabla\rho|^2$ the chain rule gives, with $u_A(\vr)$ for the
first term as a function of the position,
\begin{equation}
  \pd{\sigma_g}{R_A} = 2\,\nabla\rho_g\cdot\Bigl[\nabla u_A + \delta_{A,A(g)}\,\pd{\nabla\rho}{R}\Bigr]_g .
\end{equation}
Both terms contain second derivatives of the basis functions: $\nabla u_A$ because the gradient of a moved basis
function changes, and $\partial\nabla\rho/\partial R$, a column of the matrix of the second derivatives of the density,
because the point moves. The matrix of eq~15 of the article needs none of them. There the energy is differentiated with
respect to $\mat{P}$ at fixed positions, here with respect to a position at fixed $\mat{P}$.

\emph{Weights.} For a point that is held fixed, the position of nucleus $C$ enters $W_A$ through all $\mu_{AB}$ in which $C$ takes
part:
\begin{equation}
  \pd{\mu_{AB}}{\mat{R}_A} = -\frac{\vr-\mat{R}_A}{r_A R_{AB}} - \mu_{AB}\,\frac{\mat{R}_A-\mat{R}_B}{R_{AB}^2} , \qquad
  \pd{\mu_{AB}}{\mat{R}_B} = \frac{\vr-\mat{R}_B}{r_B R_{AB}} + \mu_{AB}\,\frac{\mat{R}_A-\mat{R}_B}{R_{AB}^2} .
\end{equation}
The derivatives of $p_A$ follow from the product rule, and
$\partial W_A/\partial\mat{R}_C = (\partial p_A/\partial\mat{R}_C)/\sum_Bp_B - p_A\sum_B(\partial p_B/\partial\mat{R}_C)/(\sum_Bp_B)^2$.
The points of atom $A$ move with nucleus $A$. Since the cell functions depend only on the differences between the
position of the point and the positions of the nuclei, the derivative with respect to the position of the point is
$-\sum_C\partial W_A/\partial\mat{R}_C$, and the derivative of the weight of a point of atom $A$ is
\begin{equation}
  \frac{\dd w_g}{\dd\mat{R}_C} = w^\mathrm{rad}_g w^\mathrm{ang}_g
  \biggl[\pd{W_A}{\mat{R}_C} - \delta_{AC}\sum_B\pd{W_A}{\mat{R}_B}\biggr]_{\vr_g} .
\end{equation}
The sum of these derivatives over all nuclei $C$ is zero: a rigid displacement of the molecule leaves the weights
unchanged. The radial and angular weights do not depend on the positions of the nuclei.

\emph{The two contributions of the grid as integrals.} For two atoms $W_B = 1 - W_A$. If the radial and angular
quadratures were exact, the points of atom $A$ would give $\int W_A\,e\,\dd\vr$ in coordinates that move with nucleus
$A$, and the points of atom $B$ would give $\int(1-W_A)\,e\,\dd\vr$ in fixed coordinates. Let nucleus $A$ move along
$z$ with the basis functions held in place, so that $e(\vr)$ does not change. Write $\partial/\partial z$ for the
derivative with respect to the position of the point and $\partial/\partial z_A$ for that with respect to the
position of the nucleus. The first integral changes by
$\int(W_A\,\partial e/\partial z + e\,\partial W_A/\partial z + e\,\partial W_A/\partial z_A)\,\dd\vr$ and the
second by $-\int e\,\partial W_A/\partial z_A\,\dd\vr$. The first term is contribution (ii); the others add up to
contribution (iii), $\int e\,\partial W_A/\partial z\,\dd\vr$. The sum of the two is
$\int\partial(W_A e)/\partial z\,\dd\vr = 0$, since $e$ vanishes far from the molecule. Figure~9 of the article shows
the two integrands for H$_2$. On the grid of $50\times24$ points per atom the two contributions are $0.157671$ and
$-0.157671\,\Eh$/bohr; on a rectangular mesh in the plane with a spacing of 0.01~bohr the two integrals are
$0.157673$ and $-0.157673\,\Eh$/bohr.

\emph{The same on a finite grid.} The two terms with $\partial W_A/\partial z_A$ are then summed by different
quadratures, on the points of atom $A$ and on those of atom $B$, and no longer cancel. Let $Q_A$ and $Q_B$ denote the
radial and angular quadratures of the two atoms, without the cell functions. Then
\begin{equation}
  \text{(iii)} = Q_A\Bigl[e\,\pd{W_A}{z}\Bigr] + (Q_A - Q_B)\Bigl[e\,\pd{W_A}{z_A}\Bigr] .
\end{equation}
The first term is the quadrature of the integrand of Figure~9c on the points of atom $A$. With $20\times8$ points per
atom the two terms are $-0.15760545$ and $-5.6\times10^{-5}\,\Eh$/bohr; with $50\times24$ points, $-0.15767129$ and
$9\times10^{-8}\,\Eh$/bohr. On the coarse grid the second term decides even the sign of the response of the grid:
(ii) plus the first term alone gives $+2.9\times10^{-6}$, (ii) plus (iii) gives $-5.3\times10^{-5}\,\Eh$/bohr. A
program written from Figure~9 alone would miss it.

\emph{Numbers.} Table~\ref{tab:forceparts} gives the parts of the derivative that are shown in Figure~8a of the article,
together with those on a coarser grid, and Table~\ref{tab:water} the deviations for water that are shown in
Figure~8b. Table~\ref{tab:watergrad} lists the two analytic gradients of water on the grid of level 0. The arrows of
Figure~10 are their differences, the gradient without the response of the grid minus the complete gradient; this is the
complete force minus the force without the response. The percentages in Section~7.3 of the article are the norms of
these differences divided by the norms of the complete gradients. The grids of Figure~8b for H$_2$ have $10\times4$, $14\times6$, $20\times8$, $28\times12$, $40\times16$,
$56\times24$, $80\times32$, $110\times44$, and $150\times60$ radii $\times$ directions per atom. The number of points
alone does not decide: with $80\times20 = 1600$ points per atom, not in this sequence, (ii) + (iii) is already
$9\times10^{-10}\,\Eh$/bohr. The converged gradient, from grids of $150\times60$ and $250\times100$ points per atom, is
$0.08716879\,\Eh$/bohr. With 160 points per atom, the gradient without (ii) and (iii) lies closer to it than the
complete one (Section~7.3 of the article).

\emph{How the points are divided.} Table~\ref{tab:division} shows that, with 1200 points per atom, the response of
the grid for H$_2$ changes by three orders of magnitude and changes its sign, depending on how the points are divided
between radii and directions. The error of the complete gradient follows the same pattern. Refining only the
directions at 60 radii increases both, refining only the radii decreases them: errors of the radial and the angular
quadrature partly cancel. In several rows the gradient without the response of the grid lies closer to the
reference than the complete one, as for 160 points in the article; it is nevertheless not the derivative of the
computed energy. An exercise for the reader: what happens if you refine the radial and the angular grid separately
for HeH$^+$?

For HeH$^+$ ($R = 1.5$~bohr, PBE, 6-31G) the sum of the forces on the two nuclei without the response of the grid is
$1.6\times10^{-7}\,\Eh$/bohr with $50\times24 = 1200$ points per atom and $2.9\times10^{-4}\,\Eh$/bohr with
$20\times8 = 160$ points.

\begin{table}
  \caption{Parts of $\dd E/\dd z$ for One Nucleus of H$_2$ (PBE, 6-31G, $R = 2.0$~bohr) in $\Eh$/bohr}
  \label{tab:forceparts}
  \begin{tabular}{lrr}
    \toprule
    & \multicolumn{2}{c}{radii $\times$ directions per atom} \\
    \cmidrule(lr){2-3}
    part & \multicolumn{1}{c}{$50\times24 = 1200$} & \multicolumn{1}{c}{$20\times8 = 160$} \\
    \midrule
    repulsion between the nuclei                             & $-0.250000$ & $-0.250000$ \\
    attraction to the moved nucleus (Hellmann--Feynman)      & $0.292130$  & $0.292114$  \\
    basis functions in the one-electron energy               & $0.541303$  & $0.541268$  \\
    basis functions in the Coulomb energy                    & $-0.565497$ & $-0.565446$ \\
    orthonormality of the orbitals                           & $-0.124151$ & $-0.124145$ \\
    $E_\xc$: (i) basis functions move                        & $0.193383$  & $0.193274$  \\
    $E_\xc$: (ii) grid points move                           & $0.157671$  & $0.157608$  \\
    $E_\xc$: (iii) weights change                            & $-0.157671$ & $-0.157662$ \\
    \midrule
    sum                                                      & $0.087169$  & $0.087012$  \\
    from differences of energies                             & $0.087169$  & $0.087012$  \\
    sum without (ii) and (iii)                               & $0.087169$  & $0.087065$  \\
    \bottomrule
  \end{tabular}
\end{table}

\begin{table}
  \caption{The Response of the Grid and the Error of the Gradient for Different Grids (H$_2$, PBE, 6-31G, $R = 2.0$~bohr)$^a$}
  \label{tab:division}
  \begin{tabular}{llccc}
    \toprule
    radii $\times$ directions & & (ii) + (iii) & $G - G_\mathrm{ref}$ & $G - \mathrm{(ii)} - \mathrm{(iii)} - G_\mathrm{ref}$ \\
    \midrule
    $30\times40$ &  & $1.7\times10^{-5}$ & $1.8\times10^{-5}$ & $4.9\times10^{-7}$ \\
    $40\times30$ &  & $1.1\times10^{-6}$ & $1.0\times10^{-6}$ & $-7.3\times10^{-8}$ \\
    $50\times24$ &  & $1.4\times10^{-7}$ & $7.9\times10^{-8}$ & $-5.8\times10^{-8}$ \\
    $60\times20$ &  & $2.8\times10^{-8}$ & $9.8\times10^{-9}$ & $-1.8\times10^{-8}$ \\
    $75\times16$ &  & $-1.5\times10^{-7}$ & $-3.1\times10^{-8}$ & $1.2\times10^{-7}$ \\
    $100\times12$ &  & $-9.4\times10^{-7}$ & $-1.0\times10^{-6}$ & $-5.8\times10^{-8}$ \\
    \midrule
    $60\times100$ & more directions & $4.6\times10^{-8}$ & $3.6\times10^{-8}$ & $-9.8\times10^{-9}$ \\
    $250\times20$ & more radii & $-7.4\times10^{-10}$ & $-8.0\times10^{-9}$ & $-7.2\times10^{-9}$ \\
    \bottomrule
  \end{tabular}

  \raggedright\footnotesize $^a$In $\Eh$/bohr. $G$: complete gradient of the second nucleus; $G_\mathrm{ref} =
  0.087168789\,\Eh$/bohr from $250\times100$ points per atom. The first six grids have 1200 points per
  atom. Last column: deviation of the gradient without the response of the grid from $G_\mathrm{ref}$.
\end{table}

\begin{table}
  \caption{Water with PBE/def2-SVP in PySCF~2.14: Deviation of the Analytic Gradient from Energy Differences on Grids
  of Different Size$^a$}
  \label{tab:water}
  \begin{tabular}{crcccc}
    \toprule
    & & \multicolumn{2}{c}{largest deviation} & \multicolumn{2}{c}{sum over the atoms} \\
    \cmidrule(lr){3-4}\cmidrule(lr){5-6}
    grid level & points & default & with response & default & with response \\
    \midrule
    0           & 2328   & $7.2\times10^{-3}$ & $7\times10^{-11}$ & $1.3\times10^{-3}$ & $<10^{-13}$ \\
    1           & 10128  & $4.6\times10^{-5}$ & $6\times10^{-11}$ & $4.6\times10^{-5}$ & $<10^{-13}$ \\
    3 (default) & 33704  & $7.3\times10^{-6}$ & $8\times10^{-11}$ & $6.6\times10^{-7}$ & $<10^{-13}$ \\
    5           & 90064  & $1.4\times10^{-7}$ & $8\times10^{-11}$ & $2.2\times10^{-7}$ & $<10^{-13}$ \\
    9           & 489832 & $1.2\times10^{-8}$ & $1\times10^{-10}$ & $1.6\times10^{-8}$ & $<10^{-13}$ \\
    \bottomrule
  \end{tabular}

  \raggedright\footnotesize $^a$In $\Eh$/bohr. Deviation: largest deviation of a Cartesian component of the gradient
  from a four-point difference quotient of the energy on the same grid (step 0.002~bohr). Sum: norm of the sum of the
  gradients over the three atoms. ``With response'': \code{grid\_response = True}. ``Points'': all points of the
  molecule; Figure~8b of the article shows them divided by three.
\end{table}

\emph{Programs.} Table~\ref{tab:defaults} collects the defaults of some programs as stated in their
documentation.

\begin{table}
  \caption{Derivatives of the Grid Weights in the Analytic Gradients of Some Programs$^a$}
  \label{tab:defaults}
  \begin{tabular}{lll}
    \toprule
    program & by default & how to switch \\
    \midrule
    PySCF 2.14    & no          & attribute \code{grid\_response} of the gradient object \\
    Molpro        & no          & \code{GRIDGRAD=1} \\
    GAMESS (US)   & yes         & \code{WTDER} in \code{\$DFT}; only with the default \code{BFCTYP=LEGACY} \\
    \bottomrule
  \end{tabular}

  \raggedright\footnotesize $^a$Sources: PySCF, source code of version 2.14.0 and online documentation; Molpro, online
  manual, section on the density functional program; GAMESS, input description of 15 July 2024. The manuals speak
  of weight derivatives and do not say whether the motion of the points, contribution (ii), is included without
  them. PySCF without \code{grid\_response} gives contribution (i) alone.
\end{table}

\clearpage
\section{The Network Functional}

The exchange functional of Section~8 of the article is $e_x = e_x^\mathrm{LDA}(\rho)\,F_x(s)$ with
$e_x^\mathrm{LDA} = -C_x\rho^{4/3}$ and the network $F_x(s) = c + \sum_j v_j\,g_j$, $g_j = g(w_js+b_j)$. With
$F_x' = \dd F_x/\dd s = \sum_j v_jw_j\,g_j(1-g_j)$, the three numbers that the program asks for are
\begin{equation}
  e_x , \qquad \pd{e_x}{\rho} = \frac43\,\frac{e_x^\mathrm{LDA}}{\rho}\,\bigl(F_x - sF_x'\bigr) , \qquad
  \pd{e_x}{\sigma} = e_x^\mathrm{LDA}\,F_x'\,\frac{s}{2\sigma} .
\end{equation}
The derivatives with respect to the parameters are $\partial e_x/\partial p_k = e_x^\mathrm{LDA}\,\partial F_x/\partial p_k$
with
\begin{equation}
  \pd{F_x}{c} = 1 , \qquad \pd{F_x}{w_j} = v_j\,g_j(1-g_j)\,s , \qquad
  \pd{F_x}{b_j} = v_j\,g_j(1-g_j) , \qquad \pd{F_x}{v_j} = g_j .
\end{equation}
The training starts from $c = 1$, $(w_1, b_1, v_1) = (2, -3, 0)$, and $(w_2, b_2, v_2) = (3, -3, 0)$ and uses
$\eta = 0.01$. Nothing in the training enforces $F_x(0) = 1$; that would need a constraint of its own. The sum $D$ of the squared deviations is 3.75 at the start, $8.8\times10^{-3}$ after 100 steps, and
$7.7\times10^{-5}$ after $10^5$ steps. Table~\ref{tab:network} compares the results of the program with the trained
network and with the formula of PBE.

\emph{Points with $\sigma = 0$.} Because the network has the slope $F_x'(0) = 0.065$, the factor
$F_x'/(2s) = \partial F_x/\partial(s^2)$ in $\partial e_x/\partial\sigma$ is unbounded at $s = 0$. The program divides
by $\max(s, 10^{-10})$ instead of $s$. This is a numerical convention: below the threshold the result is not the
derivative of the unchanged energy of the network, and at a point with $\sigma = 0$ exactly, the gradient term of
eq~15 of the article then contributes nothing. No such point occurs on the grids used here: with 60 radii and 30
directions, the smallest $s$ at a point with density is $3\times10^{-3}$ for He and $1\times10^{-2}$ for H$_2$. The
threshold for the density in Section~\ref{sec:functionals} does not cover this case.

\emph{Outside the data.} For large $s$ the trained network approaches 1.6374, the formula of PBE $1 + \kappa = 1.804$;
at $s = 5$ they differ by 0.067. At the converged density of PBE (60 radii, and 30 directions for H$_2$), the exchange energy of
the network minus that of PBE, split into the points with $s \le 3$ and those with $s > 3$, is $0.609 + 0.278$~m$\Eh$
for He, $0.056 + 0.224$~m$\Eh$ for H$_2$ at $R = 1.4$~bohr, and $0.127 + 0.238$~m$\Eh$ at $R = 2.0$~bohr. The points
with $s > 3$ hold 4.3\% (He) and 4.9\% (H$_2$) of the electrons, but give 31\%, 80\%, and 65\% of the difference. With
$F_x = (1-\lambda)F_x^\mathrm{PBE} + \lambda F_x^\mathrm{net}$, eq~22 of the article says that this difference is the
derivative of the self-consistent energy with respect to $\lambda$ at $\lambda = 0$. For H$_2$ at $R = 1.4$~bohr, two
complete calculations at $\lambda = \pm10^{-3}$ give $0.279831$~m$\Eh$ for the derivative, and the energies at
$\lambda = 1$ and 0 differ by $0.279818$~m$\Eh$. At a fixed density matrix the energy is linear in $\lambda$, so that the
derivative is exactly $E(\mat{P}_0;1) - E(\mat{P}_0;0)$, where $\mat{P}_0$ is the converged density matrix of PBE. The
two numbers therefore differ by $E(\mat{P}_0;1) - E(\mat{P}_1;1) = 1.3\times10^{-8}\,\Eh$, the energy that the
relaxation of the density to that of the network, $\mat{P}_1$, gains. Since $\mat{P}_1$ minimizes the energy of the
network in the same basis, it cannot be negative; that it is so small is a result of the calculation. It is the
counterpart of the cost of keeping $t$ in Figure~7 of the article.

\begin{table}
  \caption{The Program with the Network in Place of the Exchange Formula of PBE$^a$}
  \label{tab:network}
  \begin{tabular}{lcccc}
    \toprule
    & \multicolumn{2}{c}{$E$} & \multicolumn{2}{c}{$\dd E/\dd z$ of one nucleus} \\
    \cmidrule(lr){2-3}\cmidrule(lr){4-5}
    system & PBE & network & PBE & network \\
    \midrule
    He               & $-2.884456$ & $-2.883569$ &             &             \\
    H$_2$, $R = 1.4$ & $-1.161916$ & $-1.161636$ & $-0.006772$ & $-0.006664$ \\
    H$_2$, $R = 2.0$ & $-1.127864$ & $-1.127499$ & $0.087169$  & $0.087323$  \\
    \bottomrule
  \end{tabular}

  \raggedright\footnotesize $^a$6-31G basis, 60 radii and 30 polar angles per atom; $E$ in $\Eh$, $\dd E/\dd z$ in
  $\Eh$/bohr, $R$ in bohr.
\end{table}

\section{Exchange--Correlation Functionals}
\label{sec:functionals}

The program contains the following functions $e(\rho,\sigma)$ for closed shells, each with its two partial
derivatives: the exchange of the uniform electron gas, $e_x = -C_x\rho^{4/3}$;\cite{SI-dirac1930} the correlation energy
of the uniform gas in the parametrization of Vosko, Wilk, and Nusair (their fit to the quantum Monte Carlo
energies)\cite{SI-vwn1980} and in that of Perdew and Wang;\cite{SI-pw1992} and the exchange and correlation parts of
PBE\cite{SI-pbe1996} with $\kappa = 0.804$, $\beta = 0.06672455060314922$, $\mu = \beta\pi^2/3$, and
$\gamma = (1-\ln2)/\pi^2$. ``LDA'' in the article is the first plus the second, ``PBE'' the sum of the two parts of
PBE, and ``PBE0''\cite{SI-pbe0adamo1999} three quarters of PBE exchange, PBE correlation, and one quarter of exact
exchange. At single points the values and the partial derivatives agree with those of
Libxc\cite{SI-libxc2018} (\code{lda\_x}, \code{lda\_c\_vwn}, \code{gga\_x\_pbe}, \code{gga\_c\_pbe}) to a relative
accuracy of $10^{-15}$. Libxc returns the energy per electron, \code{zk}~$= e/\rho$, together with
\code{vrho}~$= \partial e/\partial\rho$ and \code{vsigma}~$= \partial e/\partial\sigma$ of the energy per volume $e$;
our functions return $e$ itself. No contribution is added at points where the density is below $10^{-14}$.

\section{Reference Calculations}

Table~\ref{tab:energies} compares the energies of our program with those of PySCF and ORCA.

\begin{table}
  \caption{Energies in the 6-31G Basis and Differences from Other Programs$^a$}
  \label{tab:energies}
  \setlength{\tabcolsep}{5pt}
  \begin{tabular}{llcrrr}
    \toprule
    & & & \multicolumn{2}{c}{PySCF $-$ this work} & \\
    \cmidrule(lr){4-5}
    system & method & $E$ (this work) & same grid & own grid & ORCA $-$ this work \\
    \midrule
    He                 & HF   & $-2.85516043$ & $-2\times10^{-15}$ &                     & $4\times10^{-12}$   \\
                       & LDA  & $-2.82669774$ & $<10^{-15}$        & $-9\times10^{-11}$  & $-9\times10^{-11}$  \\
                       & PBE  & $-2.88445626$ & $<10^{-15}$        & $-1\times10^{-10}$  & $-1.9\times10^{-6}$ \\
                       & PBE0 & $-2.88769420$ & $-1\times10^{-15}$ & $-8\times10^{-11}$  & $-1.4\times10^{-6}$ \\
    H$_2$, $R = 1.4$   & HF   & $-1.12674270$ & $-3\times10^{-14}$ &                     & $9\times10^{-13}$   \\
                       & LDA  & $-1.13266913$ & $-3\times10^{-14}$ & $5\times10^{-10}$   & $5\times10^{-10}$   \\
                       & PBE  & $-1.16191576$ & $-3\times10^{-14}$ & $5\times10^{-10}$   & $-1.1\times10^{-6}$ \\
                       & PBE0 & $-1.16388196$ & $-3\times10^{-14}$ & $4\times10^{-10}$   & $-8\times10^{-7}$   \\
    H$_2$, $R = 2.0$   & HF   & $-1.08381072$ & $-4\times10^{-15}$ &                     & $2\times10^{-12}$   \\
                       & LDA  & $-1.10305375$ & $-3\times10^{-15}$ & $-1.0\times10^{-9}$ & $-4\times10^{-10}$  \\
                       & PBE  & $-1.12786430$ & $-3\times10^{-15}$ & $-1.3\times10^{-9}$ & $-1.0\times10^{-6}$ \\
                       & PBE0 & $-1.12691214$ & $-3\times10^{-15}$ & $-9\times10^{-10}$  & $-7\times10^{-7}$   \\
    HeH$^+$, $R = 1.5$ & HF   & $-2.90950143$ & $9\times10^{-15}$  &                     & $4\times10^{-12}$   \\
                       & LDA  & $-2.89183381$ & $1\times10^{-14}$  & $3\times10^{-10}$   & $5\times10^{-9}$    \\
                       & PBE  & $-2.95120562$ & $9\times10^{-15}$  & $4\times10^{-10}$   & $-1.9\times10^{-6}$ \\
                       & PBE0 & $-2.95119546$ & $1\times10^{-14}$  & $4\times10^{-10}$   & $-1.4\times10^{-6}$ \\
    \bottomrule
  \end{tabular}

  \raggedright\footnotesize $^a$In $\Eh$; distances $R$ in bohr. This work: 60 radii and 30 polar angles per atom.
  ``Same grid'': PySCF with the points and weights of this work. ``Own grid'': PySCF with its grid of level 9,
  unpruned. ORCA: \code{DefGrid3}, without density fitting; for PBE and PBE0 see the text. LDA: Slater
  exchange\cite{SI-dirac1930} with the correlation functional of Vosko, Wilk, and Nusair.\cite{SI-vwn1980}
\end{table}

\emph{PySCF 2.14.0, same grid.} The points $(x_g, 0, z_g)$ and the weights $w_g$ of our grid were assigned to
\code{mf.grids.coords} and \code{mf.grids.weights}. Each point stands for the ring that the integration about the axis
has removed. This leaves the energy, the matrices, and the components of the gradient along the axis unchanged;
components perpendicular to the axis would not be averaged over the ring and were not used. Further settings: \code{small\_rho\_cutoff = 0} and
\code{conv\_tol = 1e-13}; the basis sets were passed explicitly. Systems: He, H$_2$ ($R = 1.4$ and 2.0 bohr), HeH$^+$ ($R = 1.5$ bohr), and He$_2$
($R = 3.0$ bohr); basis sets STO-3G, 6-31G, and 6-311G; methods HF, LDA, PBE, and PBE0; grids of $60\times30$ and
$20\times8$ points per atom. Largest deviations over all 105 calculations ($5$ systems $\times$ $3$ basis
sets $\times$ $7$: Hartree--Fock once, each functional on both grids): $3\times10^{-14}\,\Eh$ in the energy,
$1\times10^{-10}\,\Eh$ in $E_\xc$, $3\times10^{-10}\,\Eh$ in the orbital energies, and $1\times10^{-10}\,\Eh$/bohr in the $z$ components of the forces. With a grid that is supplied from outside, PySCF cannot include the response of the grid; its forces were
therefore compared with the sum of all our contributions except (ii) and (iii).

\emph{PySCF 2.14.0, own grid.} Grid of level 9 without pruning, \code{grid\_response = True}. In
Table~\ref{tab:energies} our energies are those of the $60\times30$ grid, and the differences reach
$1.3\times10^{-9}\,\Eh$; this is the difference quoted in Section~6 of the article. Compared with our program on a
grid of $150\times60$ points per atom, the energies differ by at most $3\times10^{-11}\,\Eh$ and the complete forces
by at most $1\times10^{-9}\,\Eh$/bohr.

\emph{ORCA 6.1.1.} Keywords \code{6-31G NoRI DefGrid3 VeryTightSCF Bohrs EnGrad} in addition to the method. With
$\beta = 0.066725$ and $\mu = 0.21952$ in place of the values given in Section~\ref{sec:functionals}, our program
reproduces the PBE and PBE0 energies of ORCA for the systems of Table~\ref{tab:energies} to $2\times10^{-9}\,\Eh$
(computed in \code{make\_numbers.py}). With the parameters of Libxc, the forces agree to $2\times10^{-9}\,\Eh$/bohr
for Hartree--Fock, to $1\times10^{-6}\,\Eh$/bohr for the LDA, and to $1\times10^{-5}\,\Eh$/bohr for PBE and PBE0.

\emph{Water.} PBE/def2-SVP in PySCF 2.14.0 with its own grids of the levels 0 to 9 and its default pruning; nuclear
positions (bohr): O $(0, 0, 0)$, H $(1.81, 0.09, 0)$, H $(-0.45, 1.76, 0.06)$. Table~\ref{tab:watergrad} gives the two
gradients on the coarsest grid. All input files, logs, and results are in the folder \code{reference}.

\begin{table}
  \caption{Water with PBE/def2-SVP in PySCF~2.14 on the Grid of Level 0: The Two Analytic Gradients$^a$}
  \label{tab:watergrad}
  \setlength{\tabcolsep}{5pt}
  \begin{tabular}{lrrrrrr}
    \toprule
    & \multicolumn{3}{c}{default} & \multicolumn{3}{c}{with response} \\
    \cmidrule(lr){2-4}\cmidrule(lr){5-7}
    nucleus & \multicolumn{1}{c}{$x$} & \multicolumn{1}{c}{$y$} & \multicolumn{1}{c}{$z$} & \multicolumn{1}{c}{$x$} & \multicolumn{1}{c}{$y$} & \multicolumn{1}{c}{$z$} \\
    \midrule
    O & $0.012197$ & $0.011034$ & $0.000393$ & $0.017813$ & $0.014304$ & $0.000347$ \\
    H & $-0.017222$ & $0.000976$ & $0.000067$ & $-0.024369$ & $0.003254$ & $0.000124$ \\
    H & $0.005640$ & $-0.013182$ & $-0.000394$ & $0.006556$ & $-0.017558$ & $-0.000471$ \\
    \bottomrule
  \end{tabular}

  \raggedright\footnotesize $^a$In $\Eh$/bohr, for the nuclei in the order and in the axes of the positions given above; the forces are the
  negatives. ``Default'': without the response of the grid; ``with response'': \code{grid\_response = True}. Figure~10
  of the article shows the first gradient minus the second.
\end{table}

\providecommand{\latin}[1]{#1}
\makeatletter
\providecommand{\doi}
  {\begingroup\let\do\@makeother\dospecials
  \catcode`\{=1 \catcode`\}=2 \doi@aux}
\providecommand{\doi@aux}[1]{\endgroup\texttt{#1}}
\makeatother
\providecommand*\mcitethebibliography{\thebibliography}
\csname @ifundefined\endcsname{endmcitethebibliography}
  {\let\endmcitethebibliography\endthebibliography}{}

\label{SI-last}


\begin{mcitethebibliography}{53}
\providecommand*\natexlab[1]{#1}
\providecommand*\mciteSetBstSublistMode[1]{}
\providecommand*\mciteSetBstMaxWidthForm[2]{}
\providecommand*\mciteBstWouldAddEndPuncttrue
  {\def\EndOfBibitem{\unskip.}}
\providecommand*\mciteBstWouldAddEndPunctfalse
  {\let\EndOfBibitem\relax}
\providecommand*\mciteSetBstMidEndSepPunct[3]{}
\providecommand*\mciteSetBstSublistLabelBeginEnd[3]{}
\providecommand*\EndOfBibitem{}
\mciteSetBstSublistMode{f}
\mciteSetBstMaxWidthForm{subitem}{(\alph{mcitesubitemcount})}
\mciteSetBstSublistLabelBeginEnd
  {\mcitemaxwidthsubitemform\space}
  {\relax}
  {\relax}

\bibitem[Parr and Yang(1989)Parr, and Yang]{parryang1989}
Parr,~R.~G.; Yang,~W. \emph{Density-Functional Theory of Atoms and Molecules};
  Oxford University Press: New York, 1989\relax
\mciteBstWouldAddEndPuncttrue
\mciteSetBstMidEndSepPunct{\mcitedefaultmidpunct}
{\mcitedefaultendpunct}{\mcitedefaultseppunct}\relax
\EndOfBibitem
\bibitem[Koch and Holthausen(2001)Koch, and Holthausen]{kochholthausen2001}
Koch,~W.; Holthausen,~M.~C. \emph{A Chemist's Guide to Density Functional
  Theory}, 2nd ed.; Wiley-VCH: Weinheim, 2001\relax
\mciteBstWouldAddEndPuncttrue
\mciteSetBstMidEndSepPunct{\mcitedefaultmidpunct}
{\mcitedefaultendpunct}{\mcitedefaultseppunct}\relax
\EndOfBibitem
\bibitem[Hohenberg and Kohn(1964)Hohenberg, and Kohn]{hk1964}
Hohenberg,~P.; Kohn,~W. Inhomogeneous Electron Gas. \emph{Phys. Rev.}
  \textbf{1964}, \emph{136}, B864--B871\relax
\mciteBstWouldAddEndPuncttrue
\mciteSetBstMidEndSepPunct{\mcitedefaultmidpunct}
{\mcitedefaultendpunct}{\mcitedefaultseppunct}\relax
\EndOfBibitem
\bibitem[Kohn and Sham(1965)Kohn, and Sham]{ks1965}
Kohn,~W.; Sham,~L.~J. Self-Consistent Equations Including Exchange and
  Correlation Effects. \emph{Phys. Rev.} \textbf{1965}, \emph{140},
  A1133--A1138\relax
\mciteBstWouldAddEndPuncttrue
\mciteSetBstMidEndSepPunct{\mcitedefaultmidpunct}
{\mcitedefaultendpunct}{\mcitedefaultseppunct}\relax
\EndOfBibitem
\bibitem[Lehtola \latin{et~al.}(2018)Lehtola, Steigemann, Oliveira, and
  Marques]{libxc2018}
Lehtola,~S.; Steigemann,~C.; Oliveira,~M. J.~T.; Marques,~M. A.~L. Recent
  Developments in {L}ibxc -- {A} Comprehensive Library of Functionals for
  Density Functional Theory. \emph{SoftwareX} \textbf{2018}, \emph{7},
  1--5\relax
\mciteBstWouldAddEndPuncttrue
\mciteSetBstMidEndSepPunct{\mcitedefaultmidpunct}
{\mcitedefaultendpunct}{\mcitedefaultseppunct}\relax
\EndOfBibitem
\bibitem[Szabo and Ostlund(1996)Szabo, and Ostlund]{szabo1996}
Szabo,~A.; Ostlund,~N.~S. \emph{Modern Quantum Chemistry: Introduction to
  Advanced Electronic Structure Theory}; Dover: Mineola, NY, 1996\relax
\mciteBstWouldAddEndPuncttrue
\mciteSetBstMidEndSepPunct{\mcitedefaultmidpunct}
{\mcitedefaultendpunct}{\mcitedefaultseppunct}\relax
\EndOfBibitem
\bibitem[Pople \latin{et~al.}(1992)Pople, Gill, and Johnson]{pgj1992}
Pople,~J.~A.; Gill,~P. M.~W.; Johnson,~B.~G. {K}ohn--{S}ham Density-Functional
  Theory within a Finite Basis Set. \emph{Chem. Phys. Lett.} \textbf{1992},
  \emph{199}, 557--560\relax
\mciteBstWouldAddEndPuncttrue
\mciteSetBstMidEndSepPunct{\mcitedefaultmidpunct}
{\mcitedefaultendpunct}{\mcitedefaultseppunct}\relax
\EndOfBibitem
\bibitem[Johnson \latin{et~al.}(1993)Johnson, Gill, and Pople]{jgp1993}
Johnson,~B.~G.; Gill,~P. M.~W.; Pople,~J.~A. The Performance of a Family of
  Density Functional Methods. \emph{J. Chem. Phys.} \textbf{1993}, \emph{98},
  5612--5626\relax
\mciteBstWouldAddEndPuncttrue
\mciteSetBstMidEndSepPunct{\mcitedefaultmidpunct}
{\mcitedefaultendpunct}{\mcitedefaultseppunct}\relax
\EndOfBibitem
\bibitem[White and Bird(1994)White, and Bird]{whitebird1994}
White,~J.~A.; Bird,~D.~M. Implementation of Gradient-Corrected
  Exchange-Correlation Potentials in {C}ar-{P}arrinello Total-Energy
  Calculations. \emph{Phys. Rev. B} \textbf{1994}, \emph{50}, 4954--4957\relax
\mciteBstWouldAddEndPuncttrue
\mciteSetBstMidEndSepPunct{\mcitedefaultmidpunct}
{\mcitedefaultendpunct}{\mcitedefaultseppunct}\relax
\EndOfBibitem
\bibitem[Lehtola \latin{et~al.}(2020)Lehtola, Blockhuys, and
  Van~Alsenoy]{lehtola2020}
Lehtola,~S.; Blockhuys,~F.; Van~Alsenoy,~C. An Overview of Self-Consistent
  Field Calculations within Finite Basis Sets. \emph{Molecules} \textbf{2020},
  \emph{25}, 1218\relax
\mciteBstWouldAddEndPuncttrue
\mciteSetBstMidEndSepPunct{\mcitedefaultmidpunct}
{\mcitedefaultendpunct}{\mcitedefaultseppunct}\relax
\EndOfBibitem
\bibitem[Lehtola(2026)]{lehtola2026}
Lehtola,~S. Automatic Generation of Exchange--Correlation Response Kernels.
  \emph{J. Chem. Phys.} \textbf{2026}, \emph{165}, 174122\relax
\mciteBstWouldAddEndPuncttrue
\mciteSetBstMidEndSepPunct{\mcitedefaultmidpunct}
{\mcitedefaultendpunct}{\mcitedefaultseppunct}\relax
\EndOfBibitem
\bibitem[Tamayo-Mendoza \latin{et~al.}(2018)Tamayo-Mendoza, Kreisbeck, Lindh,
  and Aspuru-Guzik]{tamayo2018}
Tamayo-Mendoza,~T.; Kreisbeck,~C.; Lindh,~R.; Aspuru-Guzik,~A. Automatic
  Differentiation in Quantum Chemistry with Applications to Fully Variational
  {H}artree--{F}ock. \emph{ACS Cent. Sci.} \textbf{2018}, \emph{4},
  559--566\relax
\mciteBstWouldAddEndPuncttrue
\mciteSetBstMidEndSepPunct{\mcitedefaultmidpunct}
{\mcitedefaultendpunct}{\mcitedefaultseppunct}\relax
\EndOfBibitem
\bibitem[Li \latin{et~al.}(2021)Li, Hoyer, Pederson, Sun, Cubuk, Riley, and
  Burke]{li2021}
Li,~L.; Hoyer,~S.; Pederson,~R.; Sun,~R.; Cubuk,~E.~D.; Riley,~P.; Burke,~K.
  {K}ohn-{S}ham Equations as Regularizer: Building Prior Knowledge into
  Machine-Learned Physics. \emph{Phys. Rev. Lett.} \textbf{2021}, \emph{126},
  036401\relax
\mciteBstWouldAddEndPuncttrue
\mciteSetBstMidEndSepPunct{\mcitedefaultmidpunct}
{\mcitedefaultendpunct}{\mcitedefaultseppunct}\relax
\EndOfBibitem
\bibitem[Kasim and Vinko(2021)Kasim, and Vinko]{kasim2021}
Kasim,~M.~F.; Vinko,~S.~M. Learning the Exchange-Correlation Functional from
  Nature with Fully Differentiable Density Functional Theory. \emph{Phys. Rev.
  Lett.} \textbf{2021}, \emph{127}, 126403\relax
\mciteBstWouldAddEndPuncttrue
\mciteSetBstMidEndSepPunct{\mcitedefaultmidpunct}
{\mcitedefaultendpunct}{\mcitedefaultseppunct}\relax
\EndOfBibitem
\bibitem[Zhang and Chan(2022)Zhang, and Chan]{pyscfad2022}
Zhang,~X.; Chan,~G. K.-L. Differentiable Quantum Chemistry with {PySCF} for
  Molecules and Materials at the Mean-Field Level and Beyond. \emph{J. Chem.
  Phys.} \textbf{2022}, \emph{157}, 204801\relax
\mciteBstWouldAddEndPuncttrue
\mciteSetBstMidEndSepPunct{\mcitedefaultmidpunct}
{\mcitedefaultendpunct}{\mcitedefaultseppunct}\relax
\EndOfBibitem
\bibitem[Baseden and Tye(2014)Baseden, and Tye]{baseden2014}
Baseden,~K.~A.; Tye,~J.~W. Introduction to Density Functional Theory:
  Calculations by Hand on the Helium Atom. \emph{J. Chem. Educ.} \textbf{2014},
  \emph{91}, 2116--2123\relax
\mciteBstWouldAddEndPuncttrue
\mciteSetBstMidEndSepPunct{\mcitedefaultmidpunct}
{\mcitedefaultendpunct}{\mcitedefaultseppunct}\relax
\EndOfBibitem
\bibitem[Rangkuti \latin{et~al.}(2024)Rangkuti, Faniandari, Suparmi, and
  Sarwono]{rangkuti2024}
Rangkuti,~C.~N.; Faniandari,~S.; Suparmi,~A.; Sarwono,~Y.~P. Density Functional
  Calculations on {H$_2$} Using 1s {S}later Type Orbitals. \emph{J. Chem.
  Educ.} \textbf{2024}, \emph{101}, 172--180\relax
\mciteBstWouldAddEndPuncttrue
\mciteSetBstMidEndSepPunct{\mcitedefaultmidpunct}
{\mcitedefaultendpunct}{\mcitedefaultseppunct}\relax
\EndOfBibitem
\bibitem[Ivanov and Slavchev(2024)Ivanov, and Slavchev]{ivanov2024}
Ivanov,~V.~G.; Slavchev,~B.~D. From Hydrogen to Beryllium: A Step-by-Step
  Spreadsheet-Based Introduction to the Concepts of Exchange and Correlation.
  \emph{J. Chem. Educ.} \textbf{2024}, \emph{101}, 4282--4289\relax
\mciteBstWouldAddEndPuncttrue
\mciteSetBstMidEndSepPunct{\mcitedefaultmidpunct}
{\mcitedefaultendpunct}{\mcitedefaultseppunct}\relax
\EndOfBibitem
\bibitem[Hirschi \latin{et~al.}(2023)Hirschi, Bashirova, and
  Zuehlsdorff]{hirschi2023}
Hirschi,~J.~S.; Bashirova,~D.; Zuehlsdorff,~T.~J. Opening the Density
  Functional Theory Black Box: A Collection of Pedagogic {J}upyter Notebooks.
  \emph{J. Chem. Educ.} \textbf{2023}, \emph{100}, 4496--4503\relax
\mciteBstWouldAddEndPuncttrue
\mciteSetBstMidEndSepPunct{\mcitedefaultmidpunct}
{\mcitedefaultendpunct}{\mcitedefaultseppunct}\relax
\EndOfBibitem
\bibitem[Fransson \latin{et~al.}(2023)Fransson, Delcey, Brumboiu, Hodecker, Li,
  Rinkevicius, Dreuw, Rhee, and Norman]{echem2023}
Fransson,~T.; Delcey,~M.~G.; Brumboiu,~I.~E.; Hodecker,~M.; Li,~X.;
  Rinkevicius,~Z.; Dreuw,~A.; Rhee,~Y.~M.; Norman,~P. {eChem}: A Notebook
  Exploration of Quantum Chemistry. \emph{J. Chem. Educ.} \textbf{2023},
  \emph{100}, 1664--1671\relax
\mciteBstWouldAddEndPuncttrue
\mciteSetBstMidEndSepPunct{\mcitedefaultmidpunct}
{\mcitedefaultendpunct}{\mcitedefaultseppunct}\relax
\EndOfBibitem
\bibitem[Smith \latin{et~al.}(2018)Smith, Burns, Sirianni, Nascimento, Kumar,
  James, Schriber, Zhang, Zhang, Abbott, Berquist, Lechner, Cunha, Heide,
  Waldrop, Takeshita, Alenaizan, Neuhauser, King, Simmonett, Turney, Schaefer,
  Evangelista, DePrince, Crawford, Patkowski, and Sherrill]{psi4numpy2018}
Smith,~D. G.~A.; Burns,~L.~A.; Sirianni,~D.~A.; Nascimento,~D.~R.; Kumar,~A.;
  James,~A.~M.; Schriber,~J.~B.; Zhang,~T.; Zhang,~B.; Abbott,~A.~S.
  \latin{et~al.}  {Psi4NumPy}: An Interactive Quantum Chemistry Programming
  Environment for Reference Implementations and Rapid Development. \emph{J.
  Chem. Theory Comput.} \textbf{2018}, \emph{14}, 3504--3511\relax
\mciteBstWouldAddEndPuncttrue
\mciteSetBstMidEndSepPunct{\mcitedefaultmidpunct}
{\mcitedefaultendpunct}{\mcitedefaultseppunct}\relax
\EndOfBibitem
\bibitem[Perdew \latin{et~al.}(1996)Perdew, Burke, and Ernzerhof]{pbe1996}
Perdew,~J.~P.; Burke,~K.; Ernzerhof,~M. Generalized Gradient Approximation Made
  Simple. \emph{Phys. Rev. Lett.} \textbf{1996}, \emph{77}, 3865--3868\relax
\mciteBstWouldAddEndPuncttrue
\mciteSetBstMidEndSepPunct{\mcitedefaultmidpunct}
{\mcitedefaultendpunct}{\mcitedefaultseppunct}\relax
\EndOfBibitem
\bibitem[Adamo and Barone(1999)Adamo, and Barone]{pbe0adamo1999}
Adamo,~C.; Barone,~V. Toward Reliable Density Functional Methods without
  Adjustable Parameters: The {PBE0} Model. \emph{J. Chem. Phys.} \textbf{1999},
  \emph{110}, 6158--6170\relax
\mciteBstWouldAddEndPuncttrue
\mciteSetBstMidEndSepPunct{\mcitedefaultmidpunct}
{\mcitedefaultendpunct}{\mcitedefaultseppunct}\relax
\EndOfBibitem
\bibitem[Harris \latin{et~al.}(2020)Harris, Millman, van~der Walt, Gommers,
  Virtanen, Cournapeau, Wieser, Taylor, Berg, Smith, Kern, Picus, Hoyer, van
  Kerkwijk, Brett, Haldane, del R{\'\i}o, Wiebe, Peterson, G{\'e}rard-Marchant,
  Sheppard, Reddy, Weckesser, Abbasi, Gohlke, and Oliphant]{numpy2020}
Harris,~C.~R.; Millman,~K.~J.; van~der Walt,~S.~J.; Gommers,~R.; Virtanen,~P.;
  Cournapeau,~D.; Wieser,~E.; Taylor,~J.; Berg,~S.; Smith,~N.~J. \latin{et~al.}
   Array Programming with {NumPy}. \emph{Nature} \textbf{2020}, \emph{585},
  357--362\relax
\mciteBstWouldAddEndPuncttrue
\mciteSetBstMidEndSepPunct{\mcitedefaultmidpunct}
{\mcitedefaultendpunct}{\mcitedefaultseppunct}\relax
\EndOfBibitem
\bibitem[Virtanen \latin{et~al.}(2020)Virtanen, Gommers, Oliphant, Haberland,
  Reddy, Cournapeau, Burovski, Peterson, Weckesser, Bright, van~der Walt,
  Brett, Wilson, Millman, Mayorov, Nelson, Jones, Kern, Larson, Carey, Polat,
  Feng, Moore, VanderPlas, Laxalde, Perktold, Cimrman, Henriksen, Quintero,
  Harris, Archibald, Ribeiro, Pedregosa, van Mulbregt, and {SciPy 1.0
  Contributors}]{scipy2020}
Virtanen,~P.; Gommers,~R.; Oliphant,~T.~E.; Haberland,~M.; Reddy,~T.;
  Cournapeau,~D.; Burovski,~E.; Peterson,~P.; Weckesser,~W.; Bright,~J.
  \latin{et~al.}  {SciPy} 1.0: Fundamental Algorithms for Scientific Computing
  in {P}ython. \emph{Nat. Methods} \textbf{2020}, \emph{17}, 261--272\relax
\mciteBstWouldAddEndPuncttrue
\mciteSetBstMidEndSepPunct{\mcitedefaultmidpunct}
{\mcitedefaultendpunct}{\mcitedefaultseppunct}\relax
\EndOfBibitem
\bibitem[Ghassemi~Tabrizi(2026)]{coderepo}
Ghassemi~Tabrizi,~S. Kohn--{Sham} {DFT} on a Grid: Program and Scripts of This
  Tutorial. \url{https://github.com/ghasdeke/ks-dft-grid-calculus}, 2026;
  version 1.0.2, MIT license\relax
\mciteBstWouldAddEndPuncttrue
\mciteSetBstMidEndSepPunct{\mcitedefaultmidpunct}
{\mcitedefaultendpunct}{\mcitedefaultseppunct}\relax
\EndOfBibitem
\bibitem[Sun \latin{et~al.}(2020)Sun, Zhang, Banerjee, Bao, Barbry, Blunt,
  Bogdanov, Booth, Chen, Cui, Eriksen, Gao, Guo, Hermann, Hermes, Koh, Koval,
  Lehtola, Li, Liu, Mardirossian, McClain, Motta, Mussard, Pham, Pulkin,
  Purwanto, Robinson, Ronca, Sayfutyarova, Scheurer, Schurkus, Smith, Sun, Sun,
  Upadhyay, Wagner, Wang, White, Whitfield, Williamson, Wouters, Yang, Yu, Zhu,
  Berkelbach, Sharma, Sokolov, and Chan]{pyscf2020}
Sun,~Q.; Zhang,~X.; Banerjee,~S.; Bao,~P.; Barbry,~M.; Blunt,~N.~S.;
  Bogdanov,~N.~A.; Booth,~G.~H.; Chen,~J.; Cui,~Z.-H. \latin{et~al.}  Recent
  Developments in the {PySCF} Program Package. \emph{J. Chem. Phys.}
  \textbf{2020}, \emph{153}, 024109\relax
\mciteBstWouldAddEndPuncttrue
\mciteSetBstMidEndSepPunct{\mcitedefaultmidpunct}
{\mcitedefaultendpunct}{\mcitedefaultseppunct}\relax
\EndOfBibitem
\bibitem[web()]{webpages}
Interactive pages that accompany this tutorial.
  \url{https://ghasdeke.github.io/dft-step-by-step/}, accessed 2026-12-15\relax
\mciteBstWouldAddEndPuncttrue
\mciteSetBstMidEndSepPunct{\mcitedefaultmidpunct}
{\mcitedefaultendpunct}{\mcitedefaultseppunct}\relax
\EndOfBibitem
\bibitem[Dirac(1930)]{dirac1930}
Dirac,~P. A.~M. Note on Exchange Phenomena in the {T}homas Atom. \emph{Proc.
  Cambridge Philos. Soc.} \textbf{1930}, \emph{26}, 376--385\relax
\mciteBstWouldAddEndPuncttrue
\mciteSetBstMidEndSepPunct{\mcitedefaultmidpunct}
{\mcitedefaultendpunct}{\mcitedefaultseppunct}\relax
\EndOfBibitem
\bibitem[Becke(1988)]{becke1988grid}
Becke,~A.~D. A Multicenter Numerical Integration Scheme for Polyatomic
  Molecules. \emph{J. Chem. Phys.} \textbf{1988}, \emph{88}, 2547--2553\relax
\mciteBstWouldAddEndPuncttrue
\mciteSetBstMidEndSepPunct{\mcitedefaultmidpunct}
{\mcitedefaultendpunct}{\mcitedefaultseppunct}\relax
\EndOfBibitem
\bibitem[Hehre \latin{et~al.}(1972)Hehre, Ditchfield, and Pople]{g631g1972}
Hehre,~W.~J.; Ditchfield,~R.; Pople,~J.~A. Self-Consistent Molecular Orbital
  Methods. {XII}. {F}urther Extensions of {G}aussian-Type Basis Sets for Use in
  Molecular Orbital Studies of Organic Molecules. \emph{J. Chem. Phys.}
  \textbf{1972}, \emph{56}, 2257--2261\relax
\mciteBstWouldAddEndPuncttrue
\mciteSetBstMidEndSepPunct{\mcitedefaultmidpunct}
{\mcitedefaultendpunct}{\mcitedefaultseppunct}\relax
\EndOfBibitem
\bibitem[Seidl \latin{et~al.}(1996)Seidl, G{\"o}rling, Vogl, Majewski, and
  Levy]{seidl1996}
Seidl,~A.; G{\"o}rling,~A.; Vogl,~P.; Majewski,~J.~A.; Levy,~M. Generalized
  {K}ohn-{S}ham Schemes and the Band-Gap Problem. \emph{Phys. Rev. B}
  \textbf{1996}, \emph{53}, 3764--3774\relax
\mciteBstWouldAddEndPuncttrue
\mciteSetBstMidEndSepPunct{\mcitedefaultmidpunct}
{\mcitedefaultendpunct}{\mcitedefaultseppunct}\relax
\EndOfBibitem
\bibitem[Roothaan(1951)]{roothaan1951}
Roothaan,~C. C.~J. New Developments in Molecular Orbital Theory. \emph{Rev.
  Mod. Phys.} \textbf{1951}, \emph{23}, 69--89\relax
\mciteBstWouldAddEndPuncttrue
\mciteSetBstMidEndSepPunct{\mcitedefaultmidpunct}
{\mcitedefaultendpunct}{\mcitedefaultseppunct}\relax
\EndOfBibitem
\bibitem[Hall(1951)]{hall1951}
Hall,~G.~G. The Molecular Orbital Theory of Chemical Valency {VIII}. {A} Method
  of Calculating Ionization Potentials. \emph{Proc. R. Soc. London, Ser. A}
  \textbf{1951}, \emph{205}, 541--552\relax
\mciteBstWouldAddEndPuncttrue
\mciteSetBstMidEndSepPunct{\mcitedefaultmidpunct}
{\mcitedefaultendpunct}{\mcitedefaultseppunct}\relax
\EndOfBibitem
\bibitem[Neese(2025)]{orca2025}
Neese,~F. Software Update: The {ORCA} Program System -- Version 6.0.
  \emph{WIREs Comput. Mol. Sci.} \textbf{2025}, \emph{15}, e70019\relax
\mciteBstWouldAddEndPuncttrue
\mciteSetBstMidEndSepPunct{\mcitedefaultmidpunct}
{\mcitedefaultendpunct}{\mcitedefaultseppunct}\relax
\EndOfBibitem
\bibitem[Pulay(1969)]{pulay1969}
Pulay,~P. Ab Initio Calculation of Force Constants and Equilibrium Geometries
  in Polyatomic Molecules. \emph{Mol. Phys.} \textbf{1969}, \emph{17},
  197--204\relax
\mciteBstWouldAddEndPuncttrue
\mciteSetBstMidEndSepPunct{\mcitedefaultmidpunct}
{\mcitedefaultendpunct}{\mcitedefaultseppunct}\relax
\EndOfBibitem
\bibitem[Feynman(1939)]{feynman1939}
Feynman,~R.~P. Forces in Molecules. \emph{Phys. Rev.} \textbf{1939}, \emph{56},
  340--343\relax
\mciteBstWouldAddEndPuncttrue
\mciteSetBstMidEndSepPunct{\mcitedefaultmidpunct}
{\mcitedefaultendpunct}{\mcitedefaultseppunct}\relax
\EndOfBibitem
\bibitem[Baker \latin{et~al.}(1994)Baker, Andzelm, Scheiner, and
  Delley]{baker1994}
Baker,~J.; Andzelm,~J.; Scheiner,~A.; Delley,~B. The Effect of Grid Quality and
  Weight Derivatives in Density Functional Calculations. \emph{J. Chem. Phys.}
  \textbf{1994}, \emph{101}, 8894--8902\relax
\mciteBstWouldAddEndPuncttrue
\mciteSetBstMidEndSepPunct{\mcitedefaultmidpunct}
{\mcitedefaultendpunct}{\mcitedefaultseppunct}\relax
\EndOfBibitem
\bibitem[Weigend and Ahlrichs(2005)Weigend, and Ahlrichs]{def2svp2005}
Weigend,~F.; Ahlrichs,~R. Balanced Basis Sets of Split Valence, Triple Zeta
  Valence and Quadruple Zeta Valence Quality for {H} to {Rn}: Design and
  Assessment of Accuracy. \emph{Phys. Chem. Chem. Phys.} \textbf{2005},
  \emph{7}, 3297--3305\relax
\mciteBstWouldAddEndPuncttrue
\mciteSetBstMidEndSepPunct{\mcitedefaultmidpunct}
{\mcitedefaultendpunct}{\mcitedefaultseppunct}\relax
\EndOfBibitem
\bibitem[Fournier(1990)]{fournier1990}
Fournier,~R. Second and Third Derivatives of the Linear Combination of
  {G}aussian Type Orbitals--Local Spin Density Energy. \emph{J. Chem. Phys.}
  \textbf{1990}, \emph{92}, 5422--5429\relax
\mciteBstWouldAddEndPuncttrue
\mciteSetBstMidEndSepPunct{\mcitedefaultmidpunct}
{\mcitedefaultendpunct}{\mcitedefaultseppunct}\relax
\EndOfBibitem
\bibitem[Delley(1991)]{delley1991}
Delley,~B. Analytic Energy Derivatives in the Numerical
  Local-Density-Functional Approach. \emph{J. Chem. Phys.} \textbf{1991},
  \emph{94}, 7245--7250\relax
\mciteBstWouldAddEndPuncttrue
\mciteSetBstMidEndSepPunct{\mcitedefaultmidpunct}
{\mcitedefaultendpunct}{\mcitedefaultseppunct}\relax
\EndOfBibitem
\bibitem[Johnson and Frisch(1993)Johnson, and Frisch]{johnsonfrisch1993}
Johnson,~B.~G.; Frisch,~M.~J. Analytic Second Derivatives of the
  Gradient-Corrected Density Functional Energy. {E}ffect of Quadrature Weight
  Derivatives. \emph{Chem. Phys. Lett.} \textbf{1993}, \emph{216},
  133--140\relax
\mciteBstWouldAddEndPuncttrue
\mciteSetBstMidEndSepPunct{\mcitedefaultmidpunct}
{\mcitedefaultendpunct}{\mcitedefaultseppunct}\relax
\EndOfBibitem
\bibitem[Johnson and Frisch(1994)Johnson, and Frisch]{johnsonfrisch1994}
Johnson,~B.~G.; Frisch,~M.~J. An Implementation of Analytic Second Derivatives
  of the Gradient-Corrected Density Functional Energy. \emph{J. Chem. Phys.}
  \textbf{1994}, \emph{100}, 7429--7442\relax
\mciteBstWouldAddEndPuncttrue
\mciteSetBstMidEndSepPunct{\mcitedefaultmidpunct}
{\mcitedefaultendpunct}{\mcitedefaultseppunct}\relax
\EndOfBibitem
\bibitem[Shang and Yang(2020)Shang, and Yang]{shang2020}
Shang,~H.; Yang,~J. The Moving-Grid Effect in the Harmonic Vibrational
  Frequency Calculations with Numeric Atom-Centered Orbitals. \emph{J. Phys.
  Chem. A} \textbf{2020}, \emph{124}, 2897--2906\relax
\mciteBstWouldAddEndPuncttrue
\mciteSetBstMidEndSepPunct{\mcitedefaultmidpunct}
{\mcitedefaultendpunct}{\mcitedefaultseppunct}\relax
\EndOfBibitem
\bibitem[Hirata(2023)]{hirata2022}
Hirata,~S. Nonvanishing Quadrature Derivatives in the Analytical Gradients of
  Density Functional Energies in Crystals and Helices. \emph{Mol. Phys.}
  \textbf{2023}, \emph{121}, e2086500\relax
\mciteBstWouldAddEndPuncttrue
\mciteSetBstMidEndSepPunct{\mcitedefaultmidpunct}
{\mcitedefaultendpunct}{\mcitedefaultseppunct}\relax
\EndOfBibitem
\bibitem[Nagai \latin{et~al.}(2020)Nagai, Akashi, and Sugino]{nagai2020}
Nagai,~R.; Akashi,~R.; Sugino,~O. Completing Density Functional Theory by
  Machine Learning Hidden Messages from Molecules. \emph{npj Comput. Mater.}
  \textbf{2020}, \emph{6}, 43\relax
\mciteBstWouldAddEndPuncttrue
\mciteSetBstMidEndSepPunct{\mcitedefaultmidpunct}
{\mcitedefaultendpunct}{\mcitedefaultseppunct}\relax
\EndOfBibitem
\bibitem[Kirkpatrick \latin{et~al.}(2021)Kirkpatrick, McMorrow, Turban, Gaunt,
  Spencer, Matthews, Obika, Thiry, Fortunato, Pfau, Castellanos, Petersen,
  Nelson, Kohli, Mori-S{\'a}nchez, Hassabis, and Cohen]{dm21}
Kirkpatrick,~J.; McMorrow,~B.; Turban,~D. H.~P.; Gaunt,~A.~L.; Spencer,~J.~S.;
  Matthews,~A. G. D.~G.; Obika,~A.; Thiry,~L.; Fortunato,~M.; Pfau,~D.
  \latin{et~al.}  Pushing the Frontiers of Density Functionals by Solving the
  Fractional Electron Problem. \emph{Science} \textbf{2021}, \emph{374},
  1385--1389\relax
\mciteBstWouldAddEndPuncttrue
\mciteSetBstMidEndSepPunct{\mcitedefaultmidpunct}
{\mcitedefaultendpunct}{\mcitedefaultseppunct}\relax
\EndOfBibitem
\bibitem[Luise \latin{et~al.}(2025)Luise, Huang, Vogels, Kooi, Ehlert, Lanius,
  Giesbertz, Karton, Gunceler, Battaglia, Simm, Szab{\'o}, Stanley, Bruinsma,
  Huang, Wei, Garrido~Torres, Katbashev, Chavez~Zavaleta, M{\'a}t{\'e}, Kaba,
  Sordillo, Chen, Williams-Young, Bishop, Hermann, van~den Berg, and
  Gori-Giorgi]{skala2025}
Luise,~G.; Huang,~C.-W.; Vogels,~T.; Kooi,~D.~P.; Ehlert,~S.; Lanius,~S.;
  Giesbertz,~K. J.~H.; Karton,~A.; Gunceler,~D.; Battaglia,~S. \latin{et~al.}
  Accurate and Scalable Exchange-Correlation with Deep Learning.
  arXiv:2506.14665, 2025\relax
\mciteBstWouldAddEndPuncttrue
\mciteSetBstMidEndSepPunct{\mcitedefaultmidpunct}
{\mcitedefaultendpunct}{\mcitedefaultseppunct}\relax
\EndOfBibitem
\bibitem[Baydin \latin{et~al.}(2018)Baydin, Pearlmutter, Radul, and
  Siskind]{baydin2018}
Baydin,~A.~G.; Pearlmutter,~B.~A.; Radul,~A.~A.; Siskind,~J.~M. Automatic
  Differentiation in Machine Learning: A Survey. \emph{J. Mach. Learn. Res.}
  \textbf{2018}, \emph{18}, 1--43\relax
\mciteBstWouldAddEndPuncttrue
\mciteSetBstMidEndSepPunct{\mcitedefaultmidpunct}
{\mcitedefaultendpunct}{\mcitedefaultseppunct}\relax
\EndOfBibitem
\bibitem[Lehtola and Marques(2022)Lehtola, and Marques]{lehtolamarques2022}
Lehtola,~S.; Marques,~M. A.~L. Many Recent Density Functionals Are Numerically
  Ill-Behaved. \emph{J. Chem. Phys.} \textbf{2022}, \emph{157}, 174114\relax
\mciteBstWouldAddEndPuncttrue
\mciteSetBstMidEndSepPunct{\mcitedefaultmidpunct}
{\mcitedefaultendpunct}{\mcitedefaultseppunct}\relax
\EndOfBibitem
\bibitem[Vosko \latin{et~al.}(1980)Vosko, Wilk, and Nusair]{vwn1980}
Vosko,~S.~H.; Wilk,~L.; Nusair,~M. Accurate Spin-Dependent Electron Liquid
  Correlation Energies for Local Spin Density Calculations: A Critical
  Analysis. \emph{Can. J. Phys.} \textbf{1980}, \emph{58}, 1200--1211\relax
\mciteBstWouldAddEndPuncttrue
\mciteSetBstMidEndSepPunct{\mcitedefaultmidpunct}
{\mcitedefaultendpunct}{\mcitedefaultseppunct}\relax
\EndOfBibitem
\bibitem[Perdew and Wang(1992)Perdew, and Wang]{pw1992}
Perdew,~J.~P.; Wang,~Y. Accurate and Simple Analytic Representation of the
  Electron-Gas Correlation Energy. \emph{Phys. Rev. B} \textbf{1992},
  \emph{45}, 13244--13249\relax
\mciteBstWouldAddEndPuncttrue
\mciteSetBstMidEndSepPunct{\mcitedefaultmidpunct}
{\mcitedefaultendpunct}{\mcitedefaultseppunct}\relax
\EndOfBibitem
\end{mcitethebibliography}

\begin{mcitethebibliography}{14}
\providecommand*\natexlab[1]{#1}
\providecommand*\mciteSetBstSublistMode[1]{}
\providecommand*\mciteSetBstMaxWidthForm[2]{}
\providecommand*\mciteBstWouldAddEndPuncttrue
  {\def\EndOfBibitem{\unskip.}}
\providecommand*\mciteBstWouldAddEndPunctfalse
  {\let\EndOfBibitem\relax}
\providecommand*\mciteSetBstMidEndSepPunct[3]{}
\providecommand*\mciteSetBstSublistLabelBeginEnd[3]{}
\providecommand*\EndOfBibitem{}
\mciteSetBstSublistMode{f}
\mciteSetBstMaxWidthForm{subitem}{(\alph{mcitesubitemcount})}
\mciteSetBstSublistLabelBeginEnd
  {\mcitemaxwidthsubitemform\space}
  {\relax}
  {\relax}

\bibitem[Boys(1950)]{SI-boys1950}
Boys,~S.~F. Electronic Wave Functions. {I}. {A} General Method of Calculation
  for the Stationary States of Any Molecular System. \emph{Proc. R. Soc.
  London, Ser. A} \textbf{1950}, \emph{200}, 542--554\relax
\mciteBstWouldAddEndPuncttrue
\mciteSetBstMidEndSepPunct{\mcitedefaultmidpunct}
{\mcitedefaultendpunct}{\mcitedefaultseppunct}\relax
\EndOfBibitem
\bibitem[Szabo and Ostlund(1996)Szabo, and Ostlund]{SI-szabo1996}
Szabo,~A.; Ostlund,~N.~S. \emph{Modern Quantum Chemistry: Introduction to
  Advanced Electronic Structure Theory}; Dover: Mineola, NY, 1996\relax
\mciteBstWouldAddEndPuncttrue
\mciteSetBstMidEndSepPunct{\mcitedefaultmidpunct}
{\mcitedefaultendpunct}{\mcitedefaultseppunct}\relax
\EndOfBibitem
\bibitem[Hehre \latin{et~al.}(1969)Hehre, Stewart, and Pople]{SI-sto3g1969}
Hehre,~W.~J.; Stewart,~R.~F.; Pople,~J.~A. Self-Consistent Molecular-Orbital
  Methods. {I}. {U}se of {G}aussian Expansions of {S}later-Type Atomic
  Orbitals. \emph{J. Chem. Phys.} \textbf{1969}, \emph{51}, 2657--2664\relax
\mciteBstWouldAddEndPuncttrue
\mciteSetBstMidEndSepPunct{\mcitedefaultmidpunct}
{\mcitedefaultendpunct}{\mcitedefaultseppunct}\relax
\EndOfBibitem
\bibitem[Hehre \latin{et~al.}(1972)Hehre, Ditchfield, and Pople]{SI-g631g1972}
Hehre,~W.~J.; Ditchfield,~R.; Pople,~J.~A. Self-Consistent Molecular Orbital
  Methods. {XII}. {F}urther Extensions of {G}aussian-Type Basis Sets for Use in
  Molecular Orbital Studies of Organic Molecules. \emph{J. Chem. Phys.}
  \textbf{1972}, \emph{56}, 2257--2261\relax
\mciteBstWouldAddEndPuncttrue
\mciteSetBstMidEndSepPunct{\mcitedefaultmidpunct}
{\mcitedefaultendpunct}{\mcitedefaultseppunct}\relax
\EndOfBibitem
\bibitem[Krishnan \latin{et~al.}(1980)Krishnan, Binkley, Seeger, and
  Pople]{SI-g6311g1980}
Krishnan,~R.; Binkley,~J.~S.; Seeger,~R.; Pople,~J.~A. Self-Consistent
  Molecular Orbital Methods. {XX}. {A} Basis Set for Correlated Wave Functions.
  \emph{J. Chem. Phys.} \textbf{1980}, \emph{72}, 650--654\relax
\mciteBstWouldAddEndPuncttrue
\mciteSetBstMidEndSepPunct{\mcitedefaultmidpunct}
{\mcitedefaultendpunct}{\mcitedefaultseppunct}\relax
\EndOfBibitem
\bibitem[Pritchard \latin{et~al.}(2019)Pritchard, Altarawy, Didier, Gibson, and
  Windus]{SI-bse2019}
Pritchard,~B.~P.; Altarawy,~D.; Didier,~B.; Gibson,~T.~D.; Windus,~T.~L. New
  Basis Set Exchange: An Open, Up-to-Date Resource for the Molecular Sciences
  Community. \emph{J. Chem. Inf. Model.} \textbf{2019}, \emph{59},
  4814--4820\relax
\mciteBstWouldAddEndPuncttrue
\mciteSetBstMidEndSepPunct{\mcitedefaultmidpunct}
{\mcitedefaultendpunct}{\mcitedefaultseppunct}\relax
\EndOfBibitem
\bibitem[Becke(1988)]{SI-becke1988grid}
Becke,~A.~D. A Multicenter Numerical Integration Scheme for Polyatomic
  Molecules. \emph{J. Chem. Phys.} \textbf{1988}, \emph{88}, 2547--2553\relax
\mciteBstWouldAddEndPuncttrue
\mciteSetBstMidEndSepPunct{\mcitedefaultmidpunct}
{\mcitedefaultendpunct}{\mcitedefaultseppunct}\relax
\EndOfBibitem
\bibitem[Dirac(1930)]{SI-dirac1930}
Dirac,~P. A.~M. Note on Exchange Phenomena in the {T}homas Atom. \emph{Proc.
  Cambridge Philos. Soc.} \textbf{1930}, \emph{26}, 376--385\relax
\mciteBstWouldAddEndPuncttrue
\mciteSetBstMidEndSepPunct{\mcitedefaultmidpunct}
{\mcitedefaultendpunct}{\mcitedefaultseppunct}\relax
\EndOfBibitem
\bibitem[Vosko \latin{et~al.}(1980)Vosko, Wilk, and Nusair]{SI-vwn1980}
Vosko,~S.~H.; Wilk,~L.; Nusair,~M. Accurate Spin-Dependent Electron Liquid
  Correlation Energies for Local Spin Density Calculations: A Critical
  Analysis. \emph{Can. J. Phys.} \textbf{1980}, \emph{58}, 1200--1211\relax
\mciteBstWouldAddEndPuncttrue
\mciteSetBstMidEndSepPunct{\mcitedefaultmidpunct}
{\mcitedefaultendpunct}{\mcitedefaultseppunct}\relax
\EndOfBibitem
\bibitem[Perdew and Wang(1992)Perdew, and Wang]{SI-pw1992}
Perdew,~J.~P.; Wang,~Y. Accurate and Simple Analytic Representation of the
  Electron-Gas Correlation Energy. \emph{Phys. Rev. B} \textbf{1992},
  \emph{45}, 13244--13249\relax
\mciteBstWouldAddEndPuncttrue
\mciteSetBstMidEndSepPunct{\mcitedefaultmidpunct}
{\mcitedefaultendpunct}{\mcitedefaultseppunct}\relax
\EndOfBibitem
\bibitem[Perdew \latin{et~al.}(1996)Perdew, Burke, and Ernzerhof]{SI-pbe1996}
Perdew,~J.~P.; Burke,~K.; Ernzerhof,~M. Generalized Gradient Approximation Made
  Simple. \emph{Phys. Rev. Lett.} \textbf{1996}, \emph{77}, 3865--3868\relax
\mciteBstWouldAddEndPuncttrue
\mciteSetBstMidEndSepPunct{\mcitedefaultmidpunct}
{\mcitedefaultendpunct}{\mcitedefaultseppunct}\relax
\EndOfBibitem
\bibitem[Adamo and Barone(1999)Adamo, and Barone]{SI-pbe0adamo1999}
Adamo,~C.; Barone,~V. Toward Reliable Density Functional Methods without
  Adjustable Parameters: The {PBE0} Model. \emph{J. Chem. Phys.} \textbf{1999},
  \emph{110}, 6158--6170\relax
\mciteBstWouldAddEndPuncttrue
\mciteSetBstMidEndSepPunct{\mcitedefaultmidpunct}
{\mcitedefaultendpunct}{\mcitedefaultseppunct}\relax
\EndOfBibitem
\bibitem[Lehtola \latin{et~al.}(2018)Lehtola, Steigemann, Oliveira, and
  Marques]{SI-libxc2018}
Lehtola,~S.; Steigemann,~C.; Oliveira,~M. J.~T.; Marques,~M. A.~L. Recent
  Developments in {L}ibxc -- {A} Comprehensive Library of Functionals for
  Density Functional Theory. \emph{SoftwareX} \textbf{2018}, \emph{7},
  1--5\relax
\mciteBstWouldAddEndPuncttrue
\mciteSetBstMidEndSepPunct{\mcitedefaultmidpunct}
{\mcitedefaultendpunct}{\mcitedefaultseppunct}\relax
\EndOfBibitem
\end{mcitethebibliography}
\end{document}